\pdfoutput=1
\documentclass[aip,pof,preprint,amsmath,amssymb]{revtex4-1}

\usepackage{array}[=2016-10-06]
\makeatletter\providecommand\insert@pcolumn{\insert@column}\makeatother
\usepackage[table]{xcolor}
\usepackage{graphicx}
\usepackage{booktabs}
\usepackage{siunitx}
\usepackage{array}
\usepackage{url}
\usepackage[bookmarks=true,bookmarksnumbered=true,bookmarksopen=true,
  bookmarksdepth=2,hidelinks]{hyperref}
\hypersetup{
  pdftitle={Three-dimensional modal and non-modal stability of the
    asymptotic suction boundary layer over porous and poroelastic walls:
    the reach of Squire's theorem},
  pdfauthor={Ressa Octavianty and Triwanto Simanjuntak}}

\definecolor{Gray}{gray}{0.85}

\graphicspath{{figures/}}

\begin{document}

\preprint{\parbox[c]{\textwidth}{\raggedleft\scriptsize This article may be downloaded for personal use only. Any other use requires prior permission of the author and AIP Publishing. This article appeared in R. Octavianty and T. Simanjuntak, Phys. Fluids 38, 124114 (2026) and may be found at \url{https://doi.org/10.1063/5.0349125}.}}

\title{Three-dimensional modal and non-modal stability of the
asymptotic suction boundary layer over porous and poroelastic walls:
the reach of Squire's theorem}

\author{Ressa Octavianty}
\email{ressa.octavianty@euler-institute.org}
\author{Triwanto Simanjuntak}
\affiliation{Department of Aviation Engineering, Universitas Lintas
Internasional Indonesia, Tangerang, Banten, Indonesia}
\affiliation{Indonesia Euler Institute, South Tangerang, Indonesia}

\date{2 November 2026}

\begin{abstract}
The three-dimensional modal and non-modal stability of the asymptotic
suction boundary layer (ASBL) is computed over rigid, porous and
poroelastic walls from the modified Orr--Sommerfeld equation.  The
rigid wall is the reference: at $\beta = 0$ the critical Reynolds
number and streamwise wavenumber
$(Re_{c}, \alpha_{c}) = (\num{54378.7},\,0.1555)$ agree with the
hypergeometric-function values of Yalcin et al.\
\cite{yalcin2021temporal} to within $0.0001\%$ in $Re_{c}$, and the
$\beta$ sweep,
over which $Re_{c}$ rises by a factor of $2.32$, is the exact
re-minimized image of the two-dimensional neutral curve under Squire's
theorem --- verified reference data.  A poroelastic (compliant,
permeable) wall with frequency-dependent admittance maps oblique modes
onto a two-dimensional problem over a different, stiffer wall, and no
Squire theorem follows.
Direct spanwise-wavenumber scans nonetheless find two-dimensional
disturbances to remain the most dangerous at the walls examined, on
both the Tollmien--Schlichting branch and the unstable porous-core
branch.  At the compliant, permeable walls examined with
$0.4 \le a \le 1$, that branch first becomes unstable at
$Re_{c} = \mathcal{O}(10^{2})$, a threshold set by
permeability alone and of the same order as, though below, the
Reynolds numbers at which the ASBL is observed to transition.  Optimal transient growth over the
permeable wall, by contrast, is nearly independent of permeability:
the permeability that lowers the modal threshold by more than two
orders of magnitude leaves the subcritical lift-up mechanism
essentially untouched.
\end{abstract}


\maketitle

\section{Introduction}\label{sec:intro}

The asymptotic suction boundary layer (ASBL) is one of the canonical
problems of laminar-to-turbulent transition in wall-bounded flows.
Engineering interest in delaying transition, and the associated
reduction in viscous drag, has motivated extensive theoretical,
numerical and experimental work on suction-controlled boundary layers
since the 1940s; for the general boundary-layer stability and transition
background see the review by Reshotko \cite{reshotko1976boundary}.
Unlike the Blasius boundary layer,
which grows continuously downstream, the ASBL reaches an asymptotic
streamwise velocity profile of constant thickness; its critical
Reynolds number is $\mathcal{O}(10^{4})$, two orders of magnitude
above the Blasius value.  Beyond the modal stability analysis
\cite{hughes1965stability,baldwin1970stability,hocking1975nonlinear,yalcin2021temporal},
the ASBL has been studied extensively for its subcritical and
non-modal transition behaviour: energy thresholds for transition and
their Reynolds-number scaling \cite{levin2005transition}, edge states and the
laminar--turbulent boundary \cite{kreilos2013edge}, and the effect of
wall permeability on nonlinear stability \cite{wedin2015effect}, all
building on the foundational experimental and theoretical
characterisation of the flow
\cite{fransson2001investigations,fransson2003disturbance}.

The modal critical Reynolds number follows from linear stability
theory: after linearisation about the base flow, an infinitesimal
travelling-wave disturbance satisfies the Orr--Sommerfeld equation
\cite{schlichting2016boundary,white2006viscous}, in its modified form
for the ASBL
\cite{drazin1981hydrodynamic,fransson2003disturbance,yalcin2021temporal}.
This modal problem was solved as early as Hughes and Reid
\cite{hughes1965stability}, who treated the inviscid equation by a
large-Reynolds-number asymptotic method and obtained
$Re_{c} \approx 4.7\times10^{4}$ at a streamwise wavenumber
$\alpha \approx 0.16$.  It was subsequently
re-examined by Baldwin \cite{baldwin1970stability} and by Hocking
\cite{hocking1975nonlinear}, whose numerical solution of the same
modified equation gave the corrected value $Re_{c} = \num{54370}$ at
$\alpha_{c} = 0.1555$; later modified-OS studies cluster around
$Re_{c} \approx \num{54380}$
\cite{fransson2003disturbance,yalcin2021temporal}.
A recent high-precision study by Yalcin et al.\
\cite{yalcin2021temporal}, using generalised hypergeometric functions,
locates the critical point at $Re_{c} = \num{54378.6203}$, providing a
useful target against which spectral-collocation solvers can be
benchmarked.

All of these critical-point results for the ASBL, however, concern two-dimensional disturbances, temporal modes with a purely
streamwise wavenumber ($\beta = 0$).  Neglecting spanwise disturbances
is traditionally justified by Squire's theorem
\cite{squire1933stability}: the minimum critical condition is captured
by a two-dimensional analysis, in which the Tollmien--Schlichting (TS)
mode is the first to become unstable.  Squire's ordering holds for
temporal modes with real wavenumbers; for spatiotemporal modes with a
complex spanwise wavenumber, \mbox{Oberlack} et al.\
\cite{subcritical2026oblique} have recently found subcritical oblique
modes.  All three-dimensional results here use a real spanwise
wavenumber.  The theorem, however, makes no quantitative
statement about \emph{how fast} stability is gained as the disturbance
becomes oblique.  These curves are the natural quantitative complement to the theorem:
$Re_{c}^{3D}(\beta)$, with the accompanying apex wavenumber
$\alpha_{c}^{3D}(\beta)$ and phase speed $c_{r}^{3D}(\beta)$.  They
measure the stabilisation margin available
against oblique disturbances, identify where on the two-dimensional
neutral curve the three-dimensional apex projects under the Squire
transformation, and provide reference data for non-modal and
secondary-instability studies \cite{dempsey2017vortex} that begin from
oblique modal disturbances.  This modal threshold for the three-dimensional linear stability of the ASBL is
not an additional explanation of the subcritical, non-modal transition
observed in experiments and simulations, where the critical Reynolds
number is $Re = \mathcal{O}(10^{2}\text{--}10^{3})$
\cite{levin2005transition,kreilos2013edge},
two orders of magnitude below $Re_{c} \approx \num{54380}$.

The rigid-wall analysis above, however, rests on an idealisation.  Two
independent experiments indicate that rigid-wall linear stability
theory \emph{overpredicts} the stabilising effect of suction:
Fransson and Alfredsson \cite{fransson2003disturbance} find the
measured modal decay rate lower than linear theory by a factor of
$1.72$, and Corelli Grappadelli et al.\ \cite{corelli2025grappadelli}
report that the traditional $e^{N}$ method systematically overestimates
the transition location.  Real suction surfaces, moreover, are not
rigid: the perforated and porous panels used for hybrid laminar flow
control are permeable, and permeable panels are also, to some degree,
compliant.  This motivates the stability analysis of a
\emph{poroelastic} wall, a permeable, elastically supported plate,
for which Pluvinage, Kourta and Bottaro
\cite{pluvinage2015poroelastic} formulated the ASBL problem and
analysed it in two dimensions.

For such a wall the three-dimensional question is open, and for a
reason absent in the rigid case.  The wall admittance is now
\emph{frequency dependent}, so under Squire's transformation an oblique
disturbance maps not onto the same wall at a lower Reynolds number but
onto a \emph{different}, effectively stiffer wall; no Squire-type
theorem then
guarantees that two-dimensional disturbances are the most dangerous,
and oblique modes may in principle dominate, the mechanism long
recognised for compliant surfaces (Yeo \cite{yeo1992three};
Carpenter and Gajjar \cite{carpenter1990general}).  This is in contrast to the
\emph{quasi-static} (frequency-independent) porous wall, for which
Tilton and Cortelezzi \cite{tilton2015stability}, building on their
porous-channel analysis \cite{tilton2008linear}, established that
Squire's theorem remains valid.  The two-dimensional restriction of
Pluvinage et al.\ therefore rests on a sufficiency assumption that,
for their frequency-dependent wall, does not follow from the theorem
and can be tested directly.

The present study makes three contributions, each stated to the best of
our knowledge.  First, it presents the \emph{first 3D stability
analysis of the poroelastic ASBL}, complementing the two-dimensional
analysis of Pluvinage et al.\ \cite{pluvinage2015poroelastic} and
distinct from their earlier study of swept and unswept pressure-gradient
boundary layers without suction \cite{pluvinage2014stability}, which
computes oblique modes only in the swept configuration, where the
crossflow component of the base flow makes Squire's theorem inapplicable
a priori.  Second, it constitutes the
\emph{first test of the 2D-sufficiency assumption for a poroelastic
wall in a 2D base flow}: sweeping the spanwise wavenumber on the
Tollmien--Schlichting branch and on the unstable branch present at the
soft, highly permeable wall of Pluvinage et al., two-dimensional
disturbances are found to remain the most dangerous throughout.  We
present this as a computational finding at the walls scanned ---
observed, not proved --- because the frequency-dependent wall admits no
Squire theorem and the growth rate is non-monotone in Reynolds number.
Third, because the ASBL transitions through non-modal growth at
Reynolds numbers well below the modal threshold, and because, to the
best of our knowledge, \emph{no porous-wall boundary-layer non-modal
study exists}, we compute optimal transient growth directly over the
permeable wall and find it nearly unchanged by wall permeability.  We
distinguish this incompressible, viscous, modal setting from the
compressible \emph{inviscid} impedance-wall analysis of De Broeck
et al.\ \cite{debroeck2025impedance}, whose two- versus
three-dimensional comparison concerns acoustic modes in a regime with
no Squire theorem even for rigid walls.

In this study the modified Orr--Sommerfeld--Squire system is solved
by Chebyshev collocation and used to map the
three-dimensional stability margin of the ASBL over both the rigid wall and the poroelastic wall, together with
the non-modal transient growth of the permeable wall and the
permeability and Reynolds-number dependence of the poroelastic wall's
own stability threshold.  The
paper proceeds as follows.  Section~\ref{sec:method} gives the
modified Orr--Sommerfeld formulation of the ASBL and the spectral
implementation.  Section~\ref{sec:results} treats the rigid wall, the regime within reach of Squire's theorem.
Section~\ref{sec:res-critical} presents the $\beta = 0$ critical-point benchmark together with the
temporal eigenvalue spectrum, and
Section~\ref{sec:res-beta-sweep} presents the main
rigid-wall result, the modal $\beta$-sweep of the three-dimensional
neutral apex.  Because that wall lies within reach of Squire's
theorem, the reference material it generates (the three-dimensional neutral surface and the oblique disturbance field)
is collected in Appendix~\ref{app:verification}, together with the
solver verification: the discrete-mode drift diagnostic, the
spatial--temporal dispersion-surface pairing and the benchmark
eigenvalues.
Section~\ref{sec:res-poro} extends the analysis to the compliant,
permeable (poroelastic) wall, for which the three-dimensional modal
problem does not reduce to two dimensions, and
Section~\ref{sec:res-nonmodal} complements it with the non-modal
transient growth of the porous wall; the physical reading of each
result, and its scope, is given where the result is obtained.  The
Conclusion sets the contributions against the literature and outlines
future work.

\section{Numerical method}\label{sec:method}

\subsection{Governing equations}\label{sec:method-eqns}

\begin{figure}[ht!]
  \centering
  \includegraphics{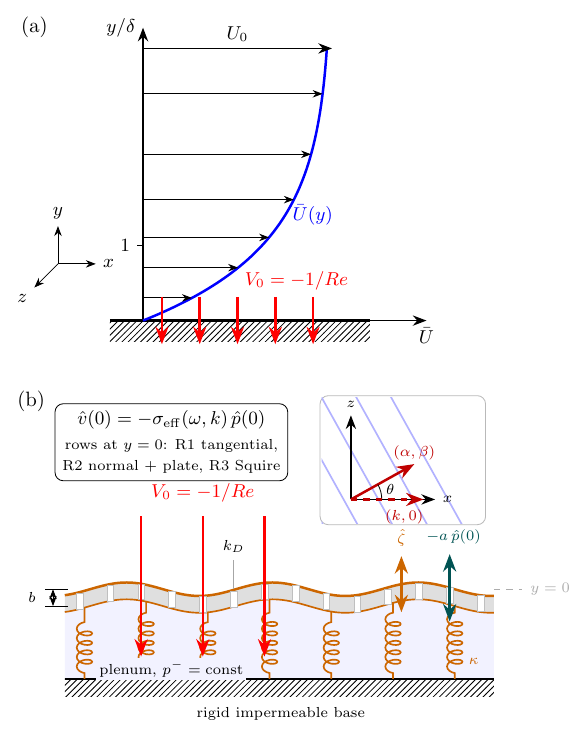}
  \caption{(a)~Base flow of the asymptotic suction boundary layer; the triad $(x,y,z)$ denotes the streamwise,
  wall-normal and spanwise directions.  (b)~The poroelastic wall: the plate displacement $\hat\zeta$ and the
  Darcy transpiration $-a\,\hat p(0)$ set the wall value through
  $\hat v(0) = -\mathrm{i}\omega\hat\zeta - a\,\hat p(0)$; the boxed
  relation is the wall response $\sigma_{\mathrm{eff}}$ of
  Eq.~\eqref{eq:sigmaeff}, which generates the three wall rows R1--R3,
  Eqs.~\mbox{\eqref{eq:R1}--\eqref{eq:R3}}, at $y = 0$ and reduces in the
  quasi-static limit to the admittance row, Eq.~\eqref{eq:exactadm}.
  Inset: an oblique disturbance in the wall plane, with wavevector
  $(\alpha,\beta)$ at angle $\theta$; the dashed vector $(k,0)$ of the
  same length is its two-dimensional partner under the Squire map of
  Eqs.~\eqref{eq:squire-map}--\eqref{eq:sigma2}.}
  \label{fig:bl}
  \label{fig:poro-wall}
\end{figure}

The base flow of the asymptotic suction boundary layer, shown in
Fig.~\ref{fig:bl}(a), can be written as
\begin{equation}
\label{eq:base}
u(y) = U_{0}\bigl(1 - e^{-y u_{s}/\nu}\bigr),
\end{equation}
where $u$, $U_{0}$ and $u_{s}$ are the streamwise, freestream and
suction velocities and $\nu$ is the kinematic viscosity.  It is the state
in which viscous and suction forces balance, so that the boundary layer
stops growing.  With displacement thickness
$\delta = \nu / u_{s}$ the Reynolds number is
$Re = U_{0}\delta / \nu = U_{0}/u_{s}$, and all quantities are
henceforth non-dimensionalised by $U_{0}$ and $\delta$, giving
$\bar{U}(y) = 1 - e^{-y}$ and a constant wall-normal base velocity
$V_{0} = -1/Re$.
More generally the mean wall-normal velocity is written
$V(y) = -g(y)/Re$, whose wall value $V(0) = V_{w}$ is the wall
suction velocity, so that $g(0) = -Re\,V_{w}$; the ASBL is the case
$g \equiv 1$, with $V(y) = V_{w} = V_{0}$.

A small three-dimensional disturbance is superposed on the base flow,
each perturbation quantity $\psi'$ with amplitude $\hat\psi$ taking the
normal-mode form
$\psi'(x,y,z,t) = \hat{\psi}(y)\,e^{i(\alpha x + \beta z - \omega t)}$,
where $\alpha$ and $\beta$ are the streamwise and spanwise
wavenumbers, $\omega = \alpha c$ is the angular frequency with $c$ the
complex phase speed, $k^{2} = \alpha^{2} + \beta^{2}$, and
$\theta = \arctan(\beta/\alpha)$ is the obliqueness angle between the
wavevector and the stream.
Linearising the Navier--Stokes equations about the base flow and
eliminating the pressure gives the Orr--Sommerfeld and Squire
equations for $\hat{v}$ and the wall-normal vorticity
$\hat{\eta} = i\beta\hat{u} - i\alpha\hat{w}$ (Schmid and Henningson
\cite{schmid2002stability}), with $\mathcal{D} = \partial/\partial y$
and a prime denoting the same derivative.

The $V_{0}$ cross-flow term is retained in both equations, giving the
\emph{modified} Orr--Sommerfeld equation, written directly in the
operator form used to assemble the eigenvalue problem,
\begin{equation}
\label{eq:mos-operator}
\Bigl[ -\tfrac{1}{Re}\bigl(\mathcal{D}^{2} - k^{2}\bigr)
+ i\alpha\bar{U} - \tfrac{1}{Re}\mathcal{D} \Bigr]
\bigl(\mathcal{D}^{2} - k^{2}\bigr)\hat{v}
- i\alpha\bar{U}''\hat{v}
= i\omega\bigl(\mathcal{D}^{2} - k^{2}\bigr)\hat{v},
\end{equation}
together with the modified Squire equation
\cite{squire1933stability}, which likewise retains a
$-\tfrac{1}{Re}\mathcal{D}\hat\eta$ advection term that the standard
formulation drops:
\begin{equation}
\label{eq:squire}
\Bigl[ -\tfrac{1}{Re}\bigl(\mathcal{D}^{2} - k^{2}\bigr)
+ i\alpha\bar{U} - \tfrac{1}{Re}\mathcal{D} \Bigr]\hat{\eta}
+ i\beta\bar{U}'\hat{v}
= i\omega\hat{\eta}.
\end{equation}
The extra $-\tfrac{1}{Re}\mathcal{D}$ inside each convective bracket is
all that distinguishes these from the standard forms, and the boundary
conditions are $\hat{v} = \mathcal{D}\hat{v} = \hat\eta = 0$ at
$y = 0$ with decay as $y \to +\infty$.  %
This is the formulation
written down by Hughes and Reid \cite{hughes1965stability}, presented
by Drazin and Reid \cite{drazin1981hydrodynamic}, and solved by
Fransson and Alfredsson \cite{fransson2003disturbance} and Yalcin
et al.\ \cite{yalcin2021temporal}; it yields
$Re_{c}=\num{54370}$--$\num{54382}$ for the smooth wall; solving it
removes the systematic offset that dropping the mean-suction terms
introduces for the ASBL.

Equations~\eqref{eq:mos-operator} and~\eqref{eq:squire} are assembled
in the standard block form of the generalised eigenvalue problem
(see Schmid and Henningson \cite{schmid2002stability})
\begin{equation}
\label{eq:gen-eig}
\mathcal{A}\,\hat{\boldsymbol{\Psi}} = \lambda\,\mathcal{B}\,\hat{\boldsymbol{\Psi}},
\qquad
\hat{\boldsymbol{\Psi}} = (\hat{v},\ \hat{\eta})^{\mathsf{T}},
\end{equation}
whose blocks are read directly off
Eqs.~\eqref{eq:mos-operator}--\eqref{eq:squire}, with eigenvalue
$\lambda = i\omega$, $\omega = \alpha c$.  The coupling is one-way:
$\hat\eta$ is forced by $\hat{v}$ but does not feed back into it, so
the wall-normal-velocity eigenvalue problem is closed on its own.
Both standard formulations are exercised here: the temporal one, in
which $\alpha$ is real and $c = c_{r} + i c_{i}$ is the eigenvalue,
growth setting in when $c_{i} > 0$; and the spatial one, in which
$\omega$ is real and $\alpha = \alpha_{r} + i\alpha_{i}$ is the
eigenvalue, $\alpha_{i} < 0$ denoting amplification.  The two are cuts
of one dispersion surface $(Re,\alpha,\omega)$ and return the same
phase speed for a given mode.

\subsection{Spectral implementation}\label{sec:method-numerical}

Equation~\eqref{eq:gen-eig} is solved by Chebyshev collocation on the
Chebyshev--Gauss--Lobatto points
\cite{malik1985spectral,schmid2002stability} (Chebyshev expansions were
introduced to the Orr--Sommerfeld problem by
Orszag~\cite{orszag1971accurate}).  To
resolve the near-wall gradients while accommodating the slow
free-stream decay, $\xi \in [-1,1]$ is mapped onto
$y \in [0, Y_{\max}]$ by the Malik \cite{malik1990numerical}
algebraic transformation
\begin{equation}
\label{eq:malik}
y \;=\; \frac{L_{c}(1+\xi)}{s - \xi}, \qquad
s = 1 + \frac{2 L_{c}}{Y_{\max}},
\end{equation}
with $L_{c}=1.5$ and $Y_{\max} = 15\,\delta$ or $30\,\delta$.  The
mapping is used for the rigid-wall computations of
Sec.~\ref{sec:results} and Appendix~\ref{app:verification} and for the
transient-growth computations of Sec.~\ref{sec:res-nonmodal}; the
admittance- and poroelastic-wall eigenvalue computations of
Sec.~\ref{sec:res-poro} use the unmapped Chebyshev--Gauss--Lobatto
grid, scaled linearly onto $y \in [0, Y_{\max}]$, with $N = 150$
unless stated otherwise.  Wall and
free-stream conditions are imposed by row replacement on the assembled
pair $(\mathcal{A}, \mathcal{B})$.

As $y \to \infty$ the disturbance decays as $e^{-ky}$ and
$e^{-\gamma y}$, where $\gamma = \sqrt{k^{2} + i\alpha Re\,(1-c)}$
(principal branch; writing $\Re$ for the real part,
$\Re\gamma \ge 0$), so the modal problem is closed by the factored
Robin pair $(\mathcal{D}+k)(\mathcal{D}+\gamma)\hat{v} = 0$ and
$(\mathcal{D}+k)(\mathcal{D}+\gamma)\mathcal{D}\hat{v} = 0$ at
$y = Y_{\max}$, which admits both decay rates; the refinement of
$\gamma$ consistent with the modified operator, and its measured
below-precision effect, are given in
Sec.~\ref{sec:method-poro-solver}.  Since $\gamma$
depends on the unknown $c$, the problem is solved by fixed-point
(Picard) iteration on $c$, with $\gamma$ taken from the previous
iterate, each step's dense generalised eigenvalue problem being solved
by the QZ algorithm (the generalised Schur decomposition of Moler and
Stewart~\cite{moler1973algorithm}).  The transient-growth
computations, which use the whole
discrete spectrum rather than one eigenvalue, instead truncate the
domain with the homogeneous conditions $\hat v = 0$ at the two outermost
collocation points and $\hat\eta = 0$ at $Y_{\max} = 15\,\delta$, so
that no eigenvalue-dependent row enters their pencil.

Each eigenvalue is classified as a genuine discrete mode
\cite{mack1976numerical} or a pseudo-eigenvalue of the continuous
spectrum \cite{grosch1978continuous,salwen1981continuous}, which the
discretisation of this strongly non-normal operator
\cite{trefethen1993stability,reddy1993pseudospectra} only
approximates, by a three-resolution drift
diagnostic over two overlapping brackets, described in
Appendix~\ref{app:verification}.  Critical Reynolds numbers are
located by two-stage bisection on $\omega_{i}=0$ and parabolic
refinement of the apex.  For the rigid-wall apexes of
Tables~\ref{tab:rec-compare} and~\ref{tab:beta-sweep} the refinement is
taken further: the neutral Reynolds number is bisected to $0.02$ at
$21$ wavenumbers bracketing the apex, and the apex is the vertex of a
least-squares parabola through all of them.  The round-off of the
dense QZ step grows rapidly with $N$ (a standard deviation in $c_{i}$
of $2\times10^{-9}$ at $N = 120$, but $9\times10^{-8}$ at $N = 200$,
equivalent to about $\pm 1$ in $Re$), so these apexes are computed at
$N = 120$; between $N = 100$ and
$N = 150$ they agree to within $0.35$ in $Re$ and $1.1\times10^{-5}$
in $\alpha$, and doubling $Y_{\max}$ from $15\,\delta$ to $30\,\delta$
moves the $\beta = 0$ apex by less than $0.05$ in $Re$.

\subsection{The poroelastic wall model}
\label{sec:method-poro-wall}

We adopt the thin-plate-plus-Darcy wall of Pluvinage \emph{et
al.}~\cite{pluvinage2015poroelastic}, sketched in
Fig.~\ref{fig:poro-wall}(b): an isotropic, untensioned porous plate of
density $\rho_p$, thickness $b$, Young modulus $E$, Poisson ratio $\nu_P$ and isotropic
permeability $k_D$, carried on spring supports of stiffness $\kappa$
over a plenum held at constant pressure above a rigid impermeable
base.  Its linearised, non-dimensional response at the wall $y = 0$ is
\begin{equation}
\label{eq:plate}
\mathcal{P}(\omega,k)\,\hat\zeta = -\hat p(0), \qquad
\mathcal{P}(\omega,k) = -\frac{\chi}{Re}\,\omega^{2}
 - \mathrm{i}\,d\,\omega + \frac{B}{Re^{3}}\,k^{4}
 + \frac{T}{Re}\,k^{2} + \kappa\,Re ,
\end{equation}
where $\hat\zeta$ is the plate displacement and $\mathcal{P}(\omega,k)$
the plate operator.  The non-dimensional groups follow the source:
$\chi = \rho_p U_{0} b/(\rho\nu)$ (plate inertia, $\rho$ the fluid density),
$B = B^{*}U_{0}/(\rho\nu^{3})$ with $B^{*} = E b^{3}/[12(1-\nu_P^2)]$
(bending stiffness), $\kappa = \kappa^{*}\nu/(\rho U_{0}^{3})$ with
$\kappa^{*} \propto E b^{3}$ (support stiffness), and the permeability
$a = k_D U_{0}/(\nu b)$; the plate is untensioned and undamped
($T = d = 0$).

The kinematic conditions on the deflected surface, linearised to
$y = 0$, are $\hat u(0) = -\hat\zeta\,\bar U'(0)$, $\hat w(0) = 0$, and
$\hat v(0) = -\mathrm{i}\omega\hat\zeta - a\,\hat p(0)$.
Eliminating $\hat\zeta$ between the normal condition and the plate
equation gives the compact effective-admittance form
\begin{equation}
\label{eq:sigmaeff}
\hat v(0) = -\sigma_{\mathrm{eff}}(\omega,k)\,\hat p(0), \qquad
\sigma_{\mathrm{eff}}(\omega,k) = a - \frac{\mathrm{i}\omega}
{\mathcal{P}(\omega,k)} .
\end{equation}
The permeability enters $\sigma_{\mathrm{eff}}$ as a constant: it carries
no factor of $\omega$ and no power of $Re$, whereas the flexibility contribution
$-\mathrm{i}\omega/\mathcal{P}$ depends on $\omega = \alpha c$ both
directly and through $\mathcal{P}$, whose plate groups are themselves
$Re$-weighted ($\chi/Re$, $B/Re^{3}$, $\kappa Re$); this frequency
dependence is what breaks the Squire reduction, as the next subsection
shows.

\paragraph{Wall rows.}
For a general oblique mode the wall pressure is eliminated through the
trace of the interior momentum balance at $y = 0$,
\begin{equation}
\label{eq:traceT}
k^{2}\hat p(0) = \mathcal{T}[\hat v] \equiv
\mathrm{i}\omega\,\mathcal{D}\hat v(0)
 + \mathrm{i}\alpha\bar U'(0)\,\hat v(0)
 + \frac{1}{Re}\bigl[g(0)\,\mathcal{D}^{2}
 + \mathcal{D}^{3} - k^{2}\mathcal{D}\bigr]\hat v(0) ,
\end{equation}
an identity satisfied by every solution of the interior equations
($g(0) = 1$ for the ASBL).  Combining this
with \eqref{eq:sigmaeff} and the kinematic relations gives the three
wall rows that replace
$\{\hat v(0) = 0,\ \mathcal{D}\hat v(0) = 0,\ \hat\eta(0) = 0\}$,
as depicted in Fig.~\ref{fig:poro-wall}(b):
\begin{align}
\text{(R1, tangential)} \quad&
(a\mathcal{P} - \mathrm{i}\omega)\,\mathcal{D}\hat v(0)
 - \mathrm{i}\alpha\bar U'(0)\,\hat v(0) = 0 ,
\label{eq:R1}\\
\text{(R2, normal + plate)} \quad&
k^{2}\mathcal{P}\,\hat v(0)
 + (a\mathcal{P} - \mathrm{i}\omega)\,\mathcal{T}[\hat v] = 0 ,
\label{eq:R2}\\
\text{(R3, Squire)} \quad&
(a\mathcal{P} - \mathrm{i}\omega)\,\hat\eta(0)
 + \mathrm{i}\beta\bar U'(0)\,\hat v(0) = 0 .
\label{eq:R3}
\end{align}
The coupling is one-way: R1 and R2 involve $\hat v$ alone, so the modal
problem remains a closed Orr--Sommerfeld eigenproblem with
$\omega$-dependent wall rows, while R3 fixes the wall value of the
\emph{forced} wall-normal vorticity $\hat\eta$. This is the
isotropic-wall reduction of Yeo~\cite{yeo1992three}, here explicit
in the $(\hat v,\hat\eta)$ variables; a consequence is that the pure
wall-normal-vorticity (Squire-mode) spectrum coincides with the
rigid-suction-wall spectrum away from wall resonances, independently of
the plate parameters.
Two limits confirm the construction: as the plate stiffens
($\mathcal{P}\to\infty$ at fixed $a$)
Eqs.~\eqref{eq:R1}--\eqref{eq:R3} collapse to the
quasi-static admittance condition $\hat v(0) = -a\,\hat p(0)$, and
with $a = 0$ in addition, to the rigid-wall conditions
$\hat v(0) = \mathcal{D}\hat v(0) = \hat\eta(0) = 0$.

\paragraph{Quasi-static limit: the exact admittance row.}
For the quasi-static limit (the wall of the transient-growth
analysis and the stiff-plate check
of the poroelastic problem) the wall row can be written in closed
form. Eliminating the
pressure through \eqref{eq:traceT} with $\mathcal{D}\hat v(0) = 0$ and
$\bar U(0) = 0$, the admittance condition $\hat v(0) = -a\,\hat p(0)$
becomes
\begin{equation}
\label{eq:exactadm}
\bigl[k^{2} + \mathrm{i}a\alpha\,\bar U'(0)\bigr]\hat v(0)
 + \frac{a}{Re}\bigl[g(0)\,\mathcal{D}^{2}
 + \mathcal{D}^{3}\bigr]\hat v(0) = 0 \qquad (y = 0) .
\end{equation}
This form makes explicit the two coefficients that depend on the
streamwise station when the wall suction varies along the wall: the
wall shear $\bar U'(0)$ and the second-derivative
coefficient $g(0) = -Re\,V_w(x)$, which is the mean-suction advection
contribution ($g(0) = 1$ in the ASBL, vanishing where suction is off).

\subsection{Frequency-dependent wall admittance and the reach of
Squire's theorem}
\label{sec:method-poro-model}

The three-dimensional modal problem over the poroelastic wall does not
reduce to two dimensions in the way the rigid-wall problem does, and it
is worth stating precisely where the reduction holds and where it
fails, because that boundary is what makes the oblique scans of
Sec.~\ref{sec:res-poro} necessary rather than redundant.

\paragraph{The interior operator reduces exactly.}
Dividing the modified Orr--Sommerfeld operator by $\mathrm{i}\alpha$,
the mean-suction term enters at the same order $1/(\alpha Re)$ as the
viscous term, so the interior equation depends on
$(\alpha,\beta,Re)$ only through the combinations $k^2 = \alpha^2 +
\beta^2$ and $\alpha Re$. The map
\begin{equation}
\label{eq:squire-map}
\alpha_{2} = k, \qquad k\,Re_{2} = \alpha\,Re_{3}, \qquad c_{2} = c_{3}
\end{equation}
therefore carries every three-dimensional interior solution onto a
two-dimensional one with identical phase speed --- the modified-operator
form of Squire's transformation, and the exact statement behind the
verification of the rigid-wall three-dimensional neutral surface
(Sec.~\ref{sec:res-beta-sweep}).
The wall-normal velocity is invariant under \eqref{eq:squire-map}, and
the wall pressure transforms by a single factor,
$\hat p_{3}(y) = (\alpha/k)\,\hat p_{2}(y)$ for all $y$
(the classical Squire pressure transformation for the modified
operator; Squire~\cite{squire1933stability},
Mack~\cite{mack1984agard}).

\paragraph{Quasi-static isotropic walls stay within one family.}
For a rigid, isotropic, quasi-static porous wall the transpiration is
proportional to the wall pressure, $\hat v(0) = -\sigma\,\hat p(0)$ with
$\sigma \geq 0$ a real constant ($\sigma = a$ for the Darcy wall). Because the pressure carries the factor
$\alpha/k$, this three-dimensional condition is identical to the
two-dimensional condition on the mapped problem with
\begin{equation}
\label{eq:sigma2}
\sigma_{2} = \frac{\alpha}{k}\,\sigma ,
\end{equation}
so the mapped wall stays inside the same one-parameter admittance
family. The reduction is then exact, and the
three-dimensional isotropic quasi-static problem is settled: Tilton and
Cortelezzi~\cite{tilton2015stability} computed it directly and found
Squire's theorem intact, the two-dimensional mode remaining the most
dangerous; the transformation, which they had proved for the porous
channel~\cite{tilton2008linear}, is the analytical reason their
numerical result had to hold.

\paragraph{The criterion.}
The velocity rescaling of oblique modes maps \emph{any} isotropic
surface response, frequency dependent included, onto \emph{an}
equivalent two-dimensional problem (Yeo~\cite{yeo1992three}). What
frequency independence adds is \emph{family closure}: only then does
the mapped wall, Eq.~\eqref{eq:sigma2}, remain a member of the original
one-parameter family, so that a Squire-type \emph{theorem} --- two-dimensional
disturbances most dangerous over the \emph{same physical wall} --- can
be stated at all.  The theorem itself takes one ingredient more, that
the two-dimensional neutral Reynolds number be non-increasing in
$\sigma$, since the reduction fixes the mapping between modes but not
the ordering of their thresholds.

\paragraph{The poroelastic wall crosses that line.}
For this wall the effective admittance of Eq.~\eqref{eq:sigmaeff},
$\sigma_{\mathrm{eff}}(\omega,k)$, is \emph{frequency dependent}. Under the map its rescaled image is a
two-dimensional problem over a \emph{different}, effectively stiffer
wall, so no Squire theorem applies at the physical wall and oblique
disturbances may in principle be the most unstable. This is the
mechanism long recognised for compliant surfaces (Yeo~\cite{yeo1992three};
Carpenter and Gajjar~\cite{carpenter1990general}); the present work
tests for it directly.

\paragraph{Positioning.}
Pluvinage, Kourta and
Bottaro~\cite{pluvinage2015poroelastic} analyse this same poroelastic
ASBL but restrict to two dimensions by invoking Squire's theorem; the
argument here is that this restriction rests on a two-dimensional
sufficiency assumption which, for a frequency-dependent wall, does not
follow from the theorem and is therefore worth testing.

The reduction and the wall rows
survive when $g$ depends on $y$,
the $g$-dependent interior terms
sitting inside the same $1/(\alpha Re)$ order; that station-wise
form is what would carry the analysis to a suction ramp, an extension
identified in the Conclusion but not pursued here.
The applicability of Squire's theorem to permeable walls has likewise
been examined in other configurations: for free-surface
films~\cite{camporeale2013interplay} and, in the compressible
impedance-wall setting, by Yu \emph{et al.}~\cite{yu2026spectral}.
For particle-laden channel flow over a porous
substrate~\cite{ramesh2026particle} the quasi-static reduction is
again exact and two-dimensional disturbances remain the most
dangerous.

\subsection{Non-modal formulation over the porous wall}
\label{sec:method-nonmodal}

For the transient-growth analysis the wall is the quasi-static
admittance condition $\hat v(0) = -a\,\hat p(0)$, i.e.\ row
\eqref{eq:exactadm}, with tangential no-slip $\mathcal{D}\hat v(0) = 0$
retained. Optimal growth is measured in the Fransson--Corbett energy
norm~\cite{fransson2003optimal},
\begin{equation}
\label{eq:energy}
G(\tau) = \frac{E(\tau)}{E(0)}, \qquad
E(t) = \frac{1}{2k^{2}}\int_{0}^{\infty}
 \bigl(-\hat v^{*}\,\Delta\hat v + \hat\eta^{*}\hat\eta\bigr)\,\mathrm{d}y , \qquad
\Delta \equiv \mathcal{D}^{2} - k^{2} ,
\end{equation}
where the asterisk denotes the complex conjugate. The optimal gain
$\Gamma = \max_{\tau} G(\tau)$, attained at $\tau = t_{\Gamma}$, is
obtained from the singular value decomposition
of the energy-norm propagator, evaluated through its modal
expansion~\cite{schmid2002stability} in the temporal framework, which is
exact for the parallel ASBL; $\Gamma_{\mathrm{opt}}$ denotes the maximum
of $\Gamma$ over $\beta$ at $\alpha = 0$, the streamwise-independent
disturbances of the lift-up mechanism, and fixed $Re$ and $a$. Because the tangential condition $\mathcal{D}\hat v(0) =
0$ is retained, the boundary term $[\hat v^{*}\,\mathcal{D}\hat v]_{0}$ in
the integration by parts vanishes \emph{even though} $\hat v(0) \neq 0$
under the admittance wall, so the by-parts form of the energy weight
requires no correction for the permeable case.

\subsection{Solution of the eigenvalue-dependent boundary conditions}
\label{sec:method-poro-solver}

The spectral discretisation is that of Sec.~\ref{sec:method-numerical}
(Chebyshev collocation, here on the unmapped grid, wall and free-stream
rows enforced by row replacement). Three points require comment.

\paragraph{Corrected free-stream decay rate.}
The far-field Robin condition must use the decay rate of the
\emph{modified} operator. With $\bar U \to 1$, $\bar U'' \to 0$ and
$g \to g_\infty$, the decaying viscous root satisfies
\begin{equation}
\label{eq:gamma}
\gamma^{2} - g_\infty\,\gamma
 - \bigl[k^{2} + \mathrm{i}\alpha Re\,(1 - c)\bigr] = 0 ,
\end{equation}
which reduces to the standard Orr--Sommerfeld root
$\sqrt{k^{2} + \mathrm{i}\alpha Re(1-c)}$ when the mean-suction term is
dropped, an $O(1)$ shift in $\gamma$.  First-order eigenvalue
perturbation between the two gives
$|\delta c| = 2.4\times10^{-12}$ near the smooth-wall critical point, at
$(\alpha, Re) = (0.155,\,\num{54380.2})$ (an
implied shift in $Re_{c}$ of $8\times10^{-6}$) and
$|\delta c| \lesssim 10^{-9}$ at the porous- and poroelastic-wall anchor
points, so the reported values are insensitive to the choice at solver
precision.  Its coefficients are Squire-invariant, so the corrected
rows respect \eqref{eq:squire-map} automatically.

\paragraph{Fixed-point iteration and its direct alternative.}
The wall rows \eqref{eq:R1}--\eqref{eq:R2} depend on the eigenvalue
through $\omega = \alpha c$, directly and through $\mathcal{P}$, and are
handled as $\gamma$ is: $\mathcal{P}$ and $(a\mathcal{P} - \mathrm{i}\omega)$
are evaluated at the previous iterate $\omega^{(k)} = \alpha c^{(k)}$.
Where this iteration is delicate --- near a branch coalescence, or in
tracing a branch across the permeability range --- the polynomial
eigenvalue problem is solved directly instead: $\mathcal{P}$ being
quadratic in $\omega$, row R2 is cubic while the interior stays linear,
and companion linearisation turns it into a linear pencil whose
solution returns every root at once.  This is the instrument behind the
branch-connectivity result of Sec.~\ref{sec:res-poro-params}.  The
transient-growth admittance problem is likewise solved as a generalised
pencil, its $\omega$-free wall and free-stream rows kept as algebraic
constraints, so that no companion step is needed there.

\paragraph{Temporal and spatial formulations.}
Pluvinage \emph{et al.}'s neutral curves are spatial; at a neutral point
the temporal and spatial framings coincide, so the temporal computation
reproduces their spatial thresholds, and a Gaster mapping is needed only for growth-rate
comparisons away from neutral. The equivalence of the two framings is
verified in Appendix~\ref{app:verification}; the three-dimensional comparison is
framed temporally, as Squire's theorem is.

\section{Rigid wall: the three-dimensional problem within reach of
Squire's theorem}\label{sec:results}

The rigid, impermeable wall is the reference member of the wall family
analysed in Sec.~\ref{sec:method-poro-model}: its three-dimensional
modal problem lies entirely within reach of Squire's transformation, so
every oblique result in this section is exactly derivable from the
two-dimensional problem.  It is therefore the controlled baseline
against which the poroelastic- and porous-wall sections
(Secs.~\ref{sec:res-poro} and~\ref{sec:res-nonmodal}) measure their
departure.

\subsection{Critical Reynolds number of ASBL temporal stability}
\label{sec:res-critical}

\begin{figure}[ht!]
  \centering
  \includegraphics[width=\columnwidth]{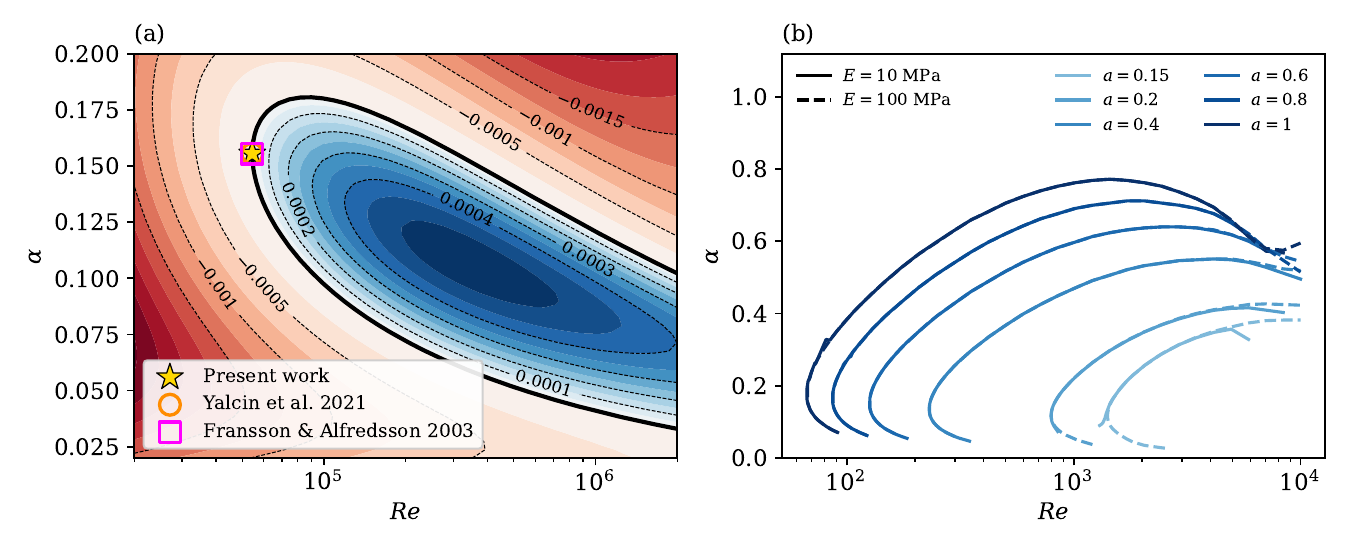}
  \caption{(a)~Temporal growth rate $\omega_{i}(Re,\alpha)$ of the
  asymptotic suction boundary layer over the rigid wall, the joint
  limit $a = 0$, $E \to \infty$ of the wall family in (b), obtained
  from the modified Orr--Sommerfeld equation (blue unstable, red
  stable; thick line $\omega_{i} = 0$).  The maximum $\omega_{i} = +5.35\times 10^{-4}$ is obtained at
  $Re \approx 3.35\times 10^{5}$ and $\alpha \approx 0.108$.  The
  present critical point (Table~\ref{tab:rec-compare}) is marked
  together with the values of Yalcin
et al.\ \cite{yalcin2021temporal} and Fransson and
Alfredsson \cite{fransson2003disturbance}.
  (b)~Neutral curves $\omega_{i} = 0$ of the unstable porous-core
  branch of the poroelastic wall in the same plane, for $a = 0.15$ to $1$
  at $E = 10$~MPa (solid) and $100$~MPa (dashed).  A curve that ends
  without closing stops where the traced branch-(A) root ends; the
  long-wave compliance mode is not traced.}
  \label{fig:omega-field}
\end{figure}

The verification in this subsection and in Appendix~\ref{app:verification}
is carried out for two-dimensional disturbances ($\beta = 0$).
Figure~\ref{fig:omega-field}(a) shows the temporal growth rate
$\omega_{i}$ of the ASBL over $Re \in [\num{2e4}, \num{2e6}]$ and
$\alpha \in [0.02, 0.20]$, the neutral curve $\omega_{i}=0$ (solid
line) separating the unstable lens from the stable region.
Figure~\ref{fig:omega-field}(b) places, in the same plane, the neutral
curves of the poroelastic walls analysed in
Sec.~\ref{sec:res-poro-params}, whose critical points lie below the rigid-wall
critical point by factors of roughly $40$ to $800$.  The critical
point is $Re_{c} = \num{54378.7}$ at $\alpha_{c} = 0.1555$ with phase
speed $c_{r} = 0.14985$, in
quantitative agreement with the literature
(Table~\ref{tab:rec-compare}): deviations in $Re_{c}$ of $0.0001\%$
from Yalcin et al.\ \cite{yalcin2021temporal}, whose
$\alpha_{c} = 0.15546$ is reproduced to within $1\times10^{-5}$, the
resolution spread of Sec.~\ref{sec:method-numerical},
$0.02\%$ from Hocking \cite{hocking1975nonlinear}, whose value Drazin
and Reid \cite{drazin1981hydrodynamic} adopt, and
$0.006\%$ from Fransson and Alfredsson
\cite{fransson2003disturbance}.

\begin{table}[ht]
  \caption{Critical Reynolds number for the smooth-wall ASBL; all
  entries start from the modified Orr--Sommerfeld equation, the
  asymptotic approximation of Hughes \& Reid being insensitive to its
  cross-flow term \cite{drazin1981hydrodynamic}.}
  \label{tab:rec-compare}
  \begin{ruledtabular}
  \begin{tabular}{lrrp{4.6cm}}
    Source & $Re_{c}$ & $\alpha_{c}$ & Method \\
    \colrule
    Hughes \& Reid 1965 \cite{hughes1965stability}
      & $\approx\num{47000}$ & $\approx 0.16$ & inviscid + asymptotic \\
    Hocking 1975 \cite{hocking1975nonlinear}
      & \num{54370} & 0.1555 & numerical \\
    Drazin \& Reid 1981 \cite{drazin1981hydrodynamic}
      & \num{54370} & 0.1555 & textbook value \\
    Fransson \& Alfredsson 2003 \cite{fransson2003disturbance}
      & \num{54382} & 0.1555 & Chebyshev spectral expansion \\
    Yalcin et al.\ 2021 \cite{yalcin2021temporal}
      & \num{54378.62} & 0.1555 & hypergeometric functions \\
    \textbf{Present work} & \textbf{\num{54378.7}} & \textbf{0.1555}
      & Chebyshev collocation (Malik-mapped) \\
  \end{tabular}
  \end{ruledtabular}
\end{table}

The eigenvalue spectra of this subsection, and the solver checks of
Tables~\ref{tab:asbl-modes} and~\ref{tab:asbl-modes-tvs}, are computed at
the reference point $(Re, \alpha) = (\num{54379.5},\,0.155)$, which is
the critical point $(Re_{c}, \alpha_{c})$
of Table~\ref{tab:rec-compare} up to a small difference that these
diagnostics do not resolve.  There the modified
Orr--Sommerfeld temporal eigenvalue spectrum, computed at $N = 200$
for both two-dimensional ($\beta = 0$) and three-dimensional
($\beta = 0.05$) disturbances, has a simple structure.  The bulk of the spectrum forms a tightly clustered
continuous-mode branch near $\omega_{r} \in [0.11, 0.15]$, with all
modes lying in the lower half-plane (temporally damped).  Well to the
left of this bulk cluster, at $\omega_{r} \approx 0.0232$, sits the
discrete Tollmien--Schlichting (TS) mode.  For the two-dimensional case the
TS eigenvalue lies essentially on the neutral line
($\omega_{i} \approx -3.0 \times 10^{-8}$, zero to within the
round-off of the $N = 200$ discretisation) with phase speed
$c_{r} \approx 0.14982$, in
agreement with the value $c_{r} = 0.14986$ implied by the
hypergeometric-function critical triple of Yalcin et al.\
\cite{yalcin2021temporal}.  The
three-dimensional ($\beta = 0.05$) mode is computed directly from
the modified Orr--Sommerfeld equation at the same $(Re, \alpha)$;
its TS eigenvalue lies clearly below the neutral line at
$\omega_{i} \approx -4.3 \times 10^{-5}$, about three orders of
magnitude larger in magnitude than the two-dimensional value.  The
oblique mode is thus damped where the two-dimensional mode is neutral,
consistent with Squire's theorem \cite{squire1933stability}.

\subsection{Effect of spanwise wavenumber on the critical condition}
\label{sec:res-beta-sweep}

From Squire's theorem, the three-dimensional critical condition
$Re_{c}^{3D} > Re_{c}^{2D}$ holds for every $\beta > 0$ under the
transformation of Eq.~\eqref{eq:squire-map}, written in this section
with the subscripts $2D$ and $3D$ for the mapped two-dimensional and
the oblique three-dimensional problem.
The neutral curve was traced at $37$ spanwise wavenumbers
$\beta \in [0,\,0.152]$, eight of which are shown in
Appendix~\ref{app:neutral-surface}, and its
apex $(Re_{c}^{3D}(\beta),\,\alpha_{c}^{3D}(\beta))$ was located at
twelve representative values of $\beta$
(Sec.~\ref{sec:method-numerical}).
The twelve critical conditions are tabulated in
Table~\ref{tab:beta-sweep}, including the phase-speed
deviation
\begin{equation}
\label{eq:cr-deviation}
\delta c_{r}(\beta) \;=\;
\frac{|c_{r}^{3D}(\beta) - c_{r}^{2D}|}{c_{r}^{2D}},
\qquad c_{r}^{2D} = c_{r}^{3D}(0) = 0.1498505,
\end{equation}
from the fixed two-dimensional critical value, the $\beta = 0$ phase
speed of the table taken unrounded.  The deviation does not come from
the Squire mapping, which preserves $c$ exactly between a
three-dimensional mode and its matched two-dimensional partner at
wavenumber $k(\beta)$, Eq.~\eqref{eq:squire-map}.  It arises because,
as $\beta$ grows, $k$ itself moves up the upper branch of the
two-dimensional neutral curve, from $0.1555$ to $0.1741$, so
$\delta c_{r}(\beta)$ measures the variation of phase speed along that
branch, taken relative to the fixed apex rather than to each mode's own
partner.

\begin{table}[!htbp]
  \caption{Critical conditions against the spanwise wavenumber $\beta$
  (modified Orr--Sommerfeld equation, $N = 120$);
  $k = [(\alpha_{c}^{3D})^{2} + \beta^{2}]^{1/2}$, and $\delta c_{r}$ is
  defined in Eq.~\eqref{eq:cr-deviation}. $Re_{c}^{\text{Squire}}$ holds
  $\alpha$ at its two-dimensional value instead of re-minimizing; it is
  shown for contrast and is not a valid application of Squire's
  theorem.}
  \label{tab:beta-sweep}
  \begin{ruledtabular}
  \footnotesize
  \begin{tabular}{rrrrrrrr}
    $\beta$ & $Re_{c}^{3D}$ & $Re_{c}^{\text{Squire}}$
            & $\alpha_{c}^{3D}$ & $c_{r}^{3D}$
            & $\omega_{c}^{3D}$ & $k$
            & $\delta c_{r}$ \\
    \colrule
    0.000 & \num{54378.7} & \num{54378.7} & $0.1555$ & $0.149850$
          & $0.023296$ & $0.1555$ & $0$ \\
    0.020 & \num{54833.6} & \num{54834.3} & $0.1544$ & $0.149863$
          & $0.023139$ & $0.1557$ & $8.2\!\times\!10^{-5}$ \\
    0.050 & \num{57398.0} & \num{57430.0} & $0.1488$ & $0.149916$
          & $0.022301$ & $0.1569$ & $4.3\!\times\!10^{-4}$ \\
    0.060 & \num{58872.3} & \num{58945.7} & $0.1458$ & $0.149934$
          & $0.021855$ & $0.1576$ & $5.6\!\times\!10^{-4}$ \\
    0.070 & \num{60747.5} & \num{60901.8} & $0.1422$ & $0.149945$
          & $0.021321$ & $0.1585$ & $6.3\!\times\!10^{-4}$ \\
    0.075 & \num{61862.2} & \num{62080.9} & $0.1402$ & $0.149945$
          & $0.021020$ & $0.1590$ & $6.3\!\times\!10^{-4}$ \\
    0.080 & \num{63113.5} & \num{63420.4} & $0.1380$ & $0.149940$
          & $0.020695$ & $0.1595$ & $6.0\!\times\!10^{-4}$ \\
    0.090 & \num{66098.6} & \num{66690.9} & $0.1332$ & $0.149908$
          & $0.019972$ & $0.1608$ & $3.8\!\times\!10^{-4}$ \\
    0.100 & \num{69891.1} & \num{71022.0} & $0.1278$ & $0.149829$
          & $0.019145$ & $0.1623$ & $1.4\!\times\!10^{-4}$ \\
    0.120 & \num{81200.6} & \num{85534.8} & $0.1147$ & $0.149411$
          & $0.017132$ & $0.1660$ & $2.9\!\times\!10^{-3}$ \\
    0.140 & \num{102314.8} & \num{125076.8} & $0.0978$ & $0.148268$
          & $0.014499$ & $0.1708$ & $1.1\!\times\!10^{-2}$ \\
    0.152 & \num{126285.8} & \num{259138.6} & $0.0848$ & $0.146882$
          & $0.012459$ & $0.1741$ & $2.0\!\times\!10^{-2}$ \\
  \end{tabular}
  \end{ruledtabular}
\end{table}

The results are collected in Table~\ref{tab:beta-sweep}; three trends
emerge.  First, the critical Reynolds number
$Re_{c}^{3D}(\beta)$ rises monotonically with $\beta$, from
$\num{54378.7}$ at $\beta = 0$ to $\num{126285.8}$ at $\beta = 0.152$
--- a factor-of-$2.32$ increase under which the two-dimensional mode
remains the most dangerous, consistent with Squire's theorem for the
modified-OS problem \cite{fransson2003disturbance,yalcin2021temporal},
as it must be.  Second, the
critical streamwise wavenumber $\alpha_{c}^{3D}(\beta)$ decreases
monotonically from $0.1555$ to $0.0848$, while the combined
wavenumber $k$ increases
from $0.1555$ to $0.1741$: the 3-D apex slides off the 2-D apex and tracks the upper
branch of the 2-D neutral curve.  This is the exact re-minimized
consequence of Squire's theorem (Eq.~\eqref{eq:squire-map})
applied correctly, over the whole two-dimensional neutral curve rather
than at a single fixed wavenumber.
Re-minimizing the mapped curve directly,
$Re_{c}^{3D}(\beta) = \min_{k}\,(k/\alpha)\,Re_{\text{neut}}^{2D}(k)$ with
$\alpha = (k^{2} - \beta^{2})^{1/2}$ and $Re_{\text{neut}}^{2D}(k)$ the
two-dimensional neutral Reynolds number on the upper branch, reproduces
every apex of Table~\ref{tab:beta-sweep} to within $3.1\times10^{-6}$ in
$Re_{c}^{3D}$ and $3\times10^{-5}$ in $k$, the resolution of the apex
location itself; each tabulated apex is in turn neutral at its mapped
partner $(k,\,\alpha Re/k)$ to $|c_{i}| < 2\times10^{-8}$. By contrast, the closed-form
estimate
$Re_{c}^{\text{Squire}} = Re_{c}^{2D}/\sqrt{1-(\beta/\alpha_{c}^{2D})^{2}}$
is obtained by holding $\alpha$ fixed at
its two-dimensional value instead of re-minimizing over $\alpha$; it
is not a valid application of the theorem, and a practitioner who
uses it directly is misled, overestimating $Re_{c}^{3D}$ by a factor
of up to $2.05$ at $\beta = 0.152$, near the cutoff
$\beta \to \alpha_{c}^{2D} \approx 0.1555$.  We retain it
only as this cautionary contrast.  Third, the phase speed $c_{r}^{3D}(\beta)$ stays
essentially constant at $c_{r}^{2D} = 0.14985$, with
$\delta c_{r}$ below $2.0\times 10^{-2}$ throughout; its shallow,
numerically resolved local maximum near $\beta \approx 0.075$ reflects
the mild non-monotonicity of $c_{r}$ along the upper branch.
This $Re_{c}^{3D}(\beta)$ curve supplements the prior modal studies of
the modified-OS ASBL, which either
treated only two-dimensional disturbances
\cite{drazin1981hydrodynamic,yalcin2021temporal} or reported
oblique-mode growth at a single experimental condition
\cite{fransson2003disturbance}.

Because this wall lies within reach of Squire's theorem, the
remaining rigid-wall material is reference data rather than new
physics, and is collected in Appendix~\ref{app:verification}: the
full neutral-curve family and its $Re_{\text{neut}}(\alpha,\beta)$
contours, as shown in Fig.~\ref{fig:neutral-combined}, and the
reconstructed three-dimensional disturbance field, as depicted in
Figs.~\ref{fig:asbl-curl-v}, \ref{fig:asbl-squire-eta} and \ref{fig:eigfun-beta}.

\section{Poroelastic wall: three-dimensional modal stability}
\label{sec:res-poro}

The remainder of the results turns from the rigid-wall baseline
above to the compliant, permeable (\emph{poroelastic}) wall, for which
the three-dimensional modal problem is open: Squire's
theorem does not reduce it to two dimensions, because the wall
admittance is frequency dependent (Sec.~\ref{sec:method-poro-model},
following the model of Pluvinage, Kourta and
Bottaro~\cite{pluvinage2015poroelastic}).

\subsection{Validation of the poroelastic boundary condition}
\label{sec:res-poro-val}

The poroelastic wall is imposed through the two eigenvalue-dependent
wall rows R1 (tangential) and R2 (normal + plate) derived in
Sec.~\ref{sec:method-poro-wall}; the plate operator
$\mathcal{P}(\omega,k)$ carries the wall's stiffness, inertia and
permeability. Two checks establish that the implementation is
correct and that it degenerates to the known limits.

First, in the \emph{stiff-plate limit} the poroelastic condition must
collapse to the quasi-static Darcy admittance condition already
verified for the rigid-porous ASBL. At the Pluvinage $a = 0.1$ neutral
apex ($\alpha = 0.1346$, $Re = \num{3182.556}$, against their quoted
$Re_{c} \simeq 3200$) the two wall conditions agree to $1.4\times10^{-7}$ in
the eigenvalue at a large but finite plate stiffness, beyond which
round-off in the $a\mathcal{P}-\mathrm{i}\omega$ prefactor grows.

\begin{figure}[ht!]
  \centering
  \includegraphics[width=\columnwidth]{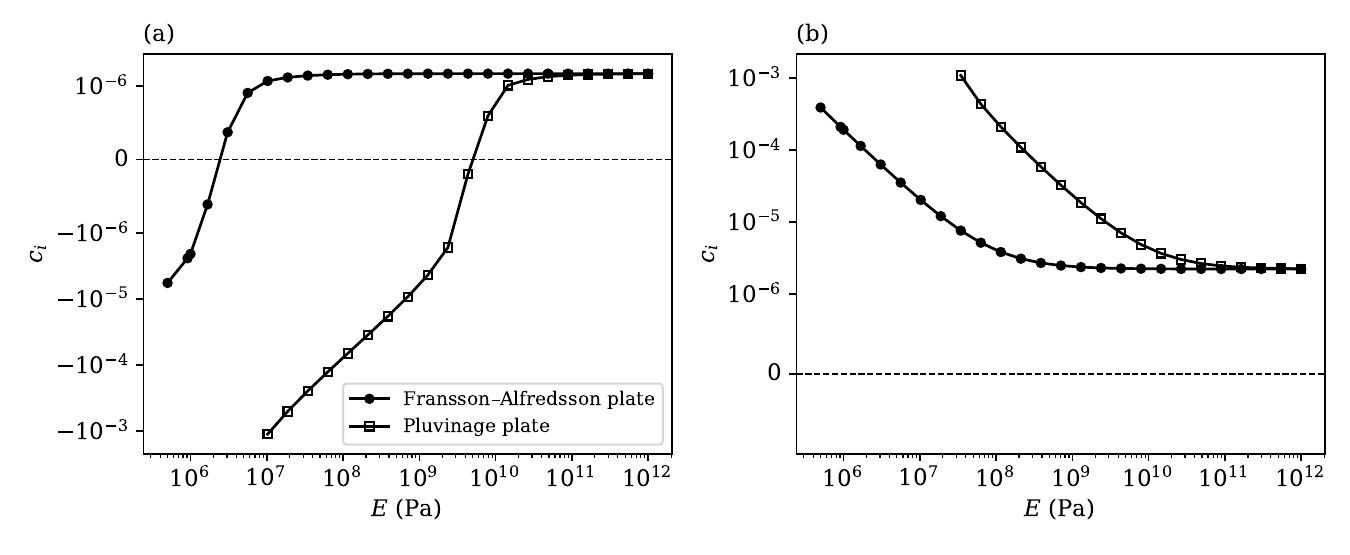}
  \caption{Imaginary phase speed $c_{i}$ against the Young modulus $E$
  for two poroelastic plates, each near the critical point of the
  corresponding rigid-porous wall: (a) $a = 0$, $Re = \num{54380}$, $\alpha = 0.1555$;
  (b) $a = 0.1$, $Re = \num{3182.6}$, $\alpha = 0.1346$.  Filled
  circles: a plate with the Fransson--Alfredsson properties
  ($b = 3.2$~mm, $U_{0} = 5$~m\,s$^{-1}$); open squares: the
  Pluvinage plate ($b = 2$~mm, $U_{0} = 40$~m\,s$^{-1}$), drawn only
  over the stiffness range on which its continuation is unambiguous,
  below which it admits the branch-(A) family.}
  \label{fig:poro-finite-elasticity}
\end{figure}

Second, the finite-elasticity trends reproduce the sign reversal
reported in Sec.~IV of Pluvinage \emph{et al.}~\cite{pluvinage2015poroelastic}:
softening the plate from rigid is stabilising at $a = 0$, at a point
near the smooth-wall apex ($\alpha = 0.1555$,
$Re = \num{54380}$), and destabilising at $a = 0.1$, with the
crossover at their quoted
$a \approx 0.033$, where a parabolic apex fit gives
$Re_c = \num{14707.87}$ (rigid) against $\num{14709.24}$ at
$E = 10^{6}$~Pa, coincident to $9.3\times10^{-3}\%$.
Figure~\ref{fig:poro-finite-elasticity} shows the reversal to be a
property of the permeability and not of the panel: repeating both
sweeps with the Pluvinage plate ($b = 2$~mm,
$U_{0} = 40$~m\,s$^{-1}$) at the same $a$, $\alpha$ and $Re$ leaves
each sign unchanged and, at equal $E$, amplifies the effect by two to
three orders of magnitude. The amplification is geometric: since
$\kappa \propto E b^{3}/U_{0}^{3}$, the thinner plate in the faster
stream has a support-stiffness group $2.1\times10^{3}$ times smaller at
equal $E$, and leaves the rigid plateau correspondingly earlier. As
$E \to \infty$ the two agree to better than $1\%$, only $a$ surviving
in $\sigma_{\mathrm{eff}}$.

\subsection{Obliqueness of the Tollmien--Schlichting branch}
\label{sec:res-poro-3dTS}

The central three-dimensional question is whether any oblique
($\beta \neq 0$) mode over the poroelastic wall is more unstable than
its two-dimensional counterpart. We address the two mode families that a
practitioner would first examine --- the Tollmien--Schlichting (TS)
branch here, and the flow--surface-interaction (FISI) / porous-core
branch in Sec.~\ref{sec:res-poro-branchA} --- and find clean
two-dimensional dominance on both, at the walls scanned. The labels
are convenient rather than absolute: the two are separate roots at the
soft, highly permeable wall, but the
porous-core branch reaches neutrality
at the TS threshold of that same wall, so which root carries which
name is itself Reynolds-number dependent.

For the TS branch we sweep $\beta$ from a two-dimensional neutral
point of the corresponding rigid-porous wall for two wall classes. For
the near-rigid Fransson--Alfredsson
plate ($E = 974$~MPa, $a = 3.854\times10^{-4}$), swept from the neutral
point $\alpha = 0.155$, $Re = \num{53171}$ of the rigid-porous wall at
that wavenumber, the growth rate falls
smoothly and monotonically with obliqueness, from $c_i \approx 0$ at
$\beta = 0$ to $c_i = -8.1\times10^{-4}$ at $\beta = 0.08$.
For the soft-plate class (the same Fransson--Alfredsson geometry,
$b = 3.2$~mm, $U_{0} = 5$~m\,s$^{-1}$, softened to $E = 10$, $20$,
$30$~MPa, at the Pluvinage $a = 0.1$ apex $\alpha = 0.1346$,
$Re = \num{3182.6}$), the two-dimensional mode is mildly unstable
($c_i = 2.07\times10^{-5}$, $1.14\times10^{-5}$, $8.36\times10^{-6}$
respectively, more unstable as the plate softens), but obliqueness
again stabilises it rapidly and monotonically: at $E = 10$~MPa the
mode crosses back to stable at $\beta \approx 0.0030$ and reaches
$c_i = -2.0\times10^{-3}$ by $\beta = 0.03$, with $E = 20$ and
$30$~MPa essentially indistinguishable once $\beta \gtrsim 0.02$.
An independent solve from a fresh initial guess at $E = 10$~MPa,
$\beta = 0.02$ reproduces the tracked eigenvalue to seven significant
figures, ruling out a switch to a different branch.
Two-dimensional dominance holds for the TS branch across the
full $E = 10$--$30$~MPa range, as shown in
Fig.~\ref{fig:poro-2d-dominance}(a) for the $10$~MPa sweep; the $20$ and
$30$~MPa sweeps coincide with it for $\beta \gtrsim 0.02$, and the
corresponding branch-(A) result of Sec.~\ref{sec:res-poro-branchA} is
shown alongside in Fig.~\ref{fig:poro-2d-dominance}(b).

\subsection{The unstable porous-core branch at the soft, highly
permeable wall}
\label{sec:res-poro-branchA}

The TS sweep tracks only the branch continuously connected to the
rigid/admittance TS mode, and so is silent on the flow--surface
branch that Pluvinage \emph{et al.}~\cite{pluvinage2015poroelastic}
identify as the seat of their absolute instability. We therefore
examine the soft, porous plate of their
Sec.~V --- $E = 10$~MPa, $b = 2$~mm, $U_{0} = 40$~m\,s$^{-1}$,
$Re = \num{28000}$, $a = 0.4$, hereafter the
\emph{soft, highly permeable} wall --- where a distinct unstable
temporal branch exists.

At this wall the temporal spectrum in the physically admissible range of phase speeds contains
three branches: an unstable one, branch~(A), with
$c = 0.2618 + 0.1271\,\mathrm{i}$ at $\alpha = 0.1808$; a damped
travelling hydroelastic wave, branch~(B) (Pluvinage's ``evanescent''
mode~1); and the damped rigid-TS continuation, branch~(C).
Branch~(A) is the one traced in
Fig.~\ref{fig:poro-branchA-connectivity}; branches~(B) and~(C), both
damped at this wall, are not plotted.
Branch~(A) is \emph{not} reached by continuing the rigid-wall TS mode
in $a$ --- that continuation lands on the damped branch~(C); the
Huerre--Monkewitz bound
$\max_{\alpha\in\mathbb{R}}\omega_i \geq \omega_{0,i}$ against
Pluvinage's absolute growth rate $\omega_{0,i} = 8.08\times10^{-3}$ is
what exposes it.

\paragraph{Physical origin.}
Branch~(A) is carried by the \emph{quasi-static porous core}: its
stiff-plate ($E\to\infty$) limit is already an unstable mode of the
admittance problem ($\omega_i = 0.0198$ at $E\to\infty$), which plate
flexibility \emph{enhances} by $16\%$ (to $\omega_i = 0.0230$ at
$E = 10$~MPa, $\alpha = 0.1808$).
The instability at this wall is therefore \emph{not} attributable to
compliance alone; permeability alone sustains it, and flexibility
enhances it. (Flexibility separately \emph{enables} the transition to
\emph{absolute} instability: Pluvinage \emph{et
al.}~\cite{pluvinage2015poroelastic} report it as the coalescence of
the evanescent hydroelastic mode, branch~(B) here, with a mode they
identify as a TS wave; the present spectrum identifies that partner
with branch~(A). Their absolute-instability mechanism is not re-derived
here.)

\paragraph{The real-$\alpha$ growth-rate maximiser.}
The most-amplified real streamwise wavenumber for branch~(A) is
$\alpha_{\max} = 0.2416$, with $\omega_{i,\max} = 0.02536$ at
$\beta = 0$.
This is a distinct quantity from Pluvinage's
$\alpha_0 = 0.1808 - 0.189\,\mathrm{i}$: theirs is the complex saddle
point of the Briggs--Bers absolute-instability construction, whereas
$\alpha_{\max}$ is the real-wavenumber temporal maximiser required for
the two-dimensional-versus-oblique comparison. The two are
complementary descriptions of the same branch, not a discrepancy; our
real-$\alpha$ peak lies $10\%$ above the growth rate at their
$\Re(\alpha_0)$.

\begin{figure}[ht!]
  \centering
  \includegraphics[width=\columnwidth]{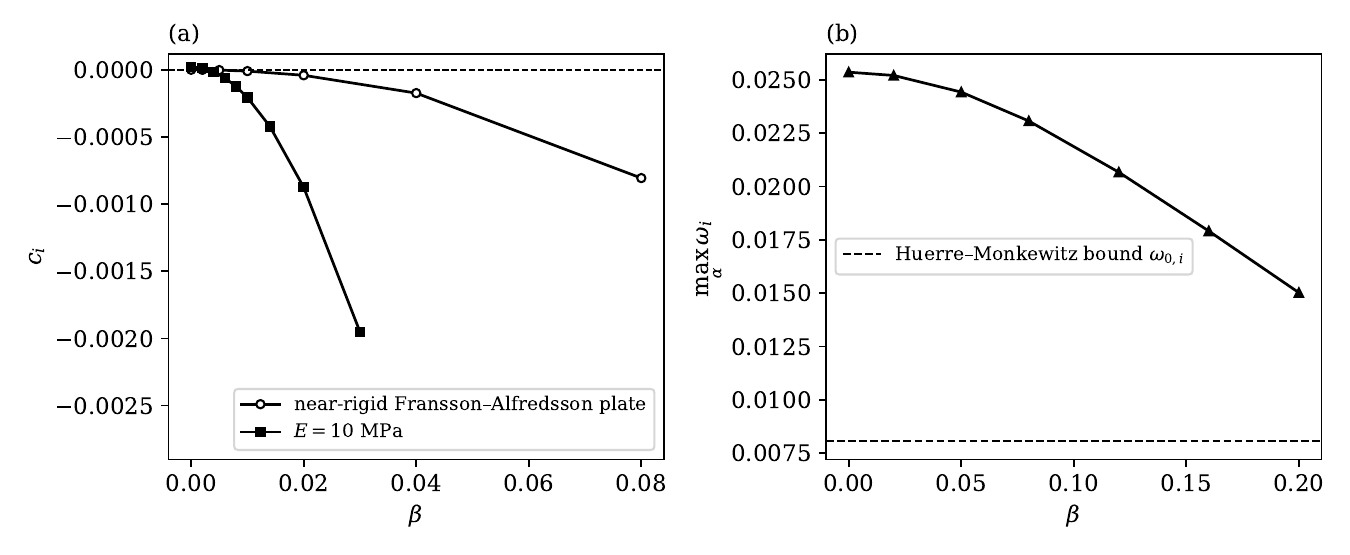}
  \caption{Two-dimensional dominance under obliqueness for both
  branches examined. (a) TS branch, $c_i(\beta)$ from a two-dimensional
  neutral point of the corresponding rigid-porous wall: the near-rigid Fransson--Alfredsson plate ($E = 974$~MPa,
  $a = 3.854\times10^{-4}$; neutral point $Re = \num{53171}$, $\alpha = 0.155$) and
  the same plate softened to $E = 10$~MPa at $a = 0.1$
  (critical point $Re = \num{3182.6}$, $\alpha = 0.1346$). (b) Porous-core branch~(A)
  at the soft, highly permeable wall ($E = 10$~MPa, $a = 0.4$,
  $Re = \num{28000}$), $\max_\alpha\omega_i(\beta)$, with the Huerre--Monkewitz bound
  $\omega_{0,i}$ marked. All three curves peak at $\beta = 0$.}
  \label{fig:poro-2d-dominance}
\end{figure}

\paragraph{Obliqueness of branch~(A).}
Figure~\ref{fig:poro-2d-dominance}(b) sweeps $\beta$, re-optimising
$\alpha$ at each station: the maximum growth rate decreases smoothly
and monotonically with obliqueness, from
$\omega_{i,\max} = 0.02536$ at $\beta = 0$ to $0.01503$ at
$\beta = 0.20$, while the maximising wavenumber drifts upward from
$\alpha_{\max} = 0.242$ to $0.281$.
Branch~(B), tracked alongside at $\alpha = 0.2416$, stays damped and flat
($\omega_i \in [-0.0234, -0.0233]$) with no coalescence in this
real-$(\alpha,\beta)$ sweep.
Two-dimensional dominance holds for branch~(A) as well, at
this wall and across the sampled $\beta$ range. The Huerre--Monkewitz
bound is met comfortably at the true peak
($\omega_{i,\max} = 0.02536 \geq 8.08\times10^{-3}$); Pluvinage's
$\omega_{0,i}$ serves here only as a published consistency target for
the real-$\alpha$ temporal growth rates, the Briggs--Bers cusp machinery
that locates the absolute threshold being outside the present scope.
Stiffening the plate from $10$ to $30$~MPa weakens the branch
($\omega_i = 0.01687$ against $0.02536$, both at $\alpha = 0.2416$).

\paragraph{Why two-dimensional disturbances dominate: a sign-alignment
reading.}
\label{sec:disc-mechanism}
The computed two-dimensional dominance, as shown in
Fig.~\ref{fig:poro-2d-dominance}, can be read through the
effective-parameter transformation of oblique modes
(Yeo~\cite{yeo1992three}): an oblique mode over a given wall at
Reynolds number $Re$ is equivalent to a two-dimensional mode over a
\emph{stiffer} wall at $Re\cos\theta$, with the wall parameters
rescaled by powers of $\cos\theta$. Under this map the poroelastic
wall presents four competing influences as $\theta$ increases: the
reduced effective Reynolds number, the increased effective stiffness,
the reduced damping quality, and the reduced effective admittance
$\tilde a = a\cos\theta$. For the TS branch the reduced Reynolds number
and admittance are stabilising, damping does not act on the undamped
plates computed here, and the stiffness is destabilising at small $a$
but stabilising at $a = 0.1$, as shown in
Fig.~\ref{fig:poro-finite-elasticity}, so two-dimensional dominance is the expected outcome; for the
porous-core branch the factors are more finely balanced, which is why
the direct scan was necessary.
We emphasise (Yeo's own caveat) that these sign arguments are
heuristics, not theorems: what the scans resolve is the balance at the
sampled walls, not a general proof.

\paragraph{Scope.}
The two-dimensional dominance we report is \emph{observed, not proved},
and its scope should be stated precisely. The three-dimensional scans
cover specific walls and Reynolds numbers --- the near-rigid and
soft-plate TS cases, and the single soft, highly permeable wall for
the porous-core branch; the growth rate of branch~(A) is non-monotone in
$Re$ (Sec.~\ref{sec:res-poro-params}), so other Reynolds numbers are
not excluded by these data.
The obliqueness scan shown in Fig.~\ref{fig:poro-2d-dominance}(b)
re-optimises $\alpha$ at each $\beta$, but the connectivity sweep in
$a$ depicted in Fig.~\ref{fig:poro-branchA-connectivity}(a) is taken at
the fixed
$\alpha = \alpha_{\max}$ of the $\beta = 0$ peak, not re-optimised
along $a$.

\subsection{Permeability and Reynolds-number dependence of
branch~(A)}
\label{sec:res-poro-params}

Two-dimensional disturbances being the dangerous ones on both
branches, it is the two-dimensional branch whose parameter dependence
matters: everything in this subsection is therefore computed at
$\beta = 0$. We take in turn the two axes along which the soft, highly permeable
wall sits, its permeability and its Reynolds number.

\begin{figure}[ht!]
  \centering
  \includegraphics[width=\columnwidth]{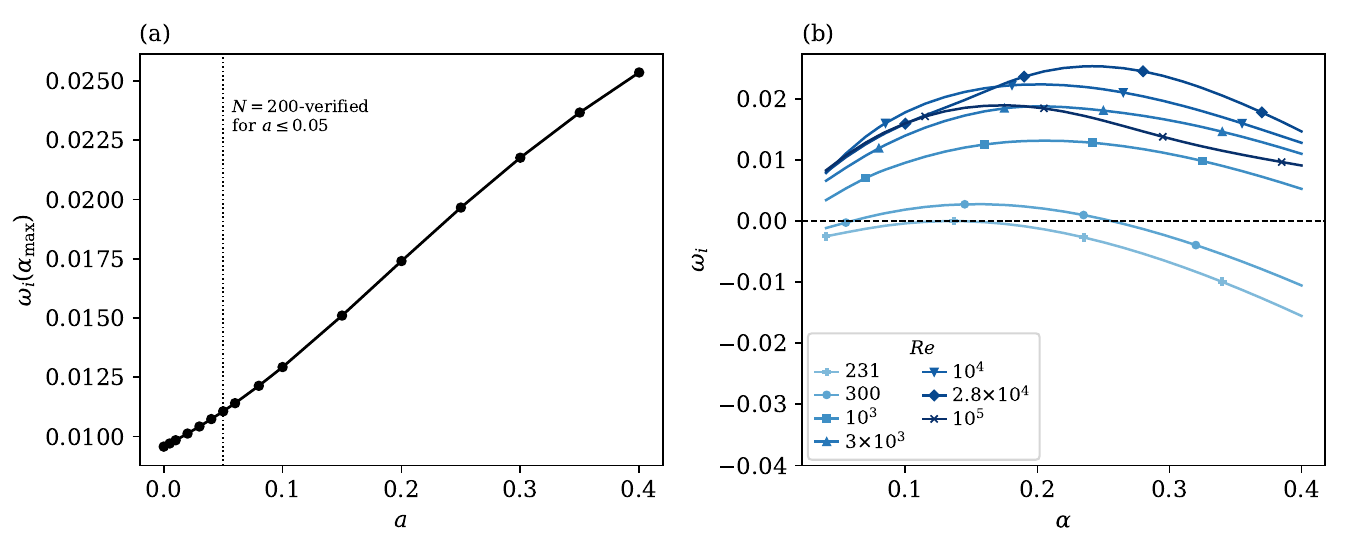}
  \caption{The unstable branch~(A) at the soft, highly permeable wall
  ($E = 10$~MPa, $\beta = 0$). (a)~Growth rate $\omega_i$ at fixed
  $\alpha = \alpha_{\max} = 0.242$, the most-amplified wavenumber at
  $a = 0.4$, against permeability at $Re = \num{28000}$
  ($N = 150$); for $a \le 0.05$, left of the dotted line, recomputation at
  $N = 200$ shifts $c$ by $3\times10^{-4}$.
  (b)~Growth rate $\omega_i$ against streamwise wavenumber $\alpha$ at
  $a = 0.4$, for several $Re$; the dashed line is the neutral level
  $\omega_i = 0$.}
  \label{fig:poro-branchA-connectivity}
\end{figure}

\paragraph{Connectivity: one family across the permeability range.}
Branch~(A) is a single smooth eigenvalue family over the entire
permeability range $a \in [0, 0.4]$ at this wall. Its growth rate
falls gently and monotonically from
$\omega_{i,\max} = 0.02536$ at $a = 0.4$ to $\omega_i = 0.00961$ at
$a = 0$, with no bifurcation, fold or termination at any intermediate
$a$, as shown in Fig.~\ref{fig:poro-branchA-connectivity}(a).

The zero-permeability limit of this family is the \emph{flexible,
impermeable} wall (the rigid wall is recovered only in the joint limit
$a \to 0$, $\mathcal{P}\to\infty$); at $a = 0$ the branch is a
compliance-driven instability, with phase speed
$c_r = 0.2193$ just below the in-vacuo plate-resonance phase speed
$c_{\mathrm{res}} = 0.2296$.
Thus \emph{either} mechanism alone sustains the instability at this
operating point --- permeability at rigid-plate stiffness, or
compliance at zero permeability --- and the two together make it
strongest.

\paragraph{Reynolds-number dependence.}
Everything above is computed at the operating Reynolds number of
Pluvinage \emph{et al.}, $Re = \num{28000}$. Sweeping $\alpha$ at six
Reynolds numbers between $300$ and $10^{5}$ at the same wall shows
that the branch is not a feature of that single station, as depicted
in Fig.~\ref{fig:poro-branchA-connectivity}(b). It is unstable at every
Reynolds number sampled: at $Re = 300$ over a finite band
$0.06 \lesssim \alpha \lesssim 0.26$, with a peak growth rate of
$2.76\times10^{-3}$, and at $Re \geq 10^{3}$ across the whole scanned
interval $0.04 \leq \alpha \leq 0.40$. The peak growth rate rises with
Reynolds number --- $1.32\times10^{-2}$ at $Re = 10^{3}$,
$1.88\times10^{-2}$ at $3\times10^{3}$, $2.24\times10^{-2}$ at
$10^{4}$ --- attains the value $\omega_{i,\max} = 0.02536$ quoted
above at $Re = \num{28000}$, and falls again by $Re = 10^{5}$, so this
wall is operated close to the Reynolds number of strongest branch-(A)
amplification. Across the six sampled Reynolds numbers the most-amplified
wavenumber varies only weakly, $\alpha_{\max} = 0.16$--$0.24$.
Below $Re = 300$ the unstable band of branch~(A) closes on this
interval: the critical Reynolds number of branch~(A) at this wall is
$Re_{c} = 231$, attained at
$\alpha_{c} = 0.137$ with $c_{r} = 0.422$; the lowest curve of
Fig.~\ref{fig:poro-branchA-connectivity}(b) is the corresponding
critical curve, tangent to $\omega_i = 0$ at that single wavenumber.
That threshold is smaller than the rigid-wall
$Re_{c} \approx \num{54380}$ by a factor of $236$, and it lies just
below the Reynolds numbers, between about $320$ and $1200$, at which
the ASBL is observed to transition subcritically
\cite{levin2005transition,kreilos2013edge}.
At this wall, then, the modal threshold and the transition-relevant
Reynolds numbers are of the same order, rather than the two orders
apart that separate them at the rigid wall. Both statements are scoped to
branch~(A) on the scanned interval $\alpha \geq 0.04$. A separate
long-wave mode that requires plate compliance --- it is absent when the
plate is made rigid --- already has $c_i > 0$ at this wall for
$Re = 150$ and $\alpha = 0.01$, with $\omega_i \approx 1.6\times10^{-5}$;
its neutral curve lies below the wavenumber range scanned here and is
left to future work, so $Re_{c} = 231$ is the threshold of branch~(A)
rather than of the wall as a whole. Wall permeability therefore does
more than lower the linear threshold: it brings the threshold down to
the order of the Reynolds numbers at which the subcritical mechanisms
act.

\begin{figure}[ht!]
  \centering
  \includegraphics[width=\columnwidth]{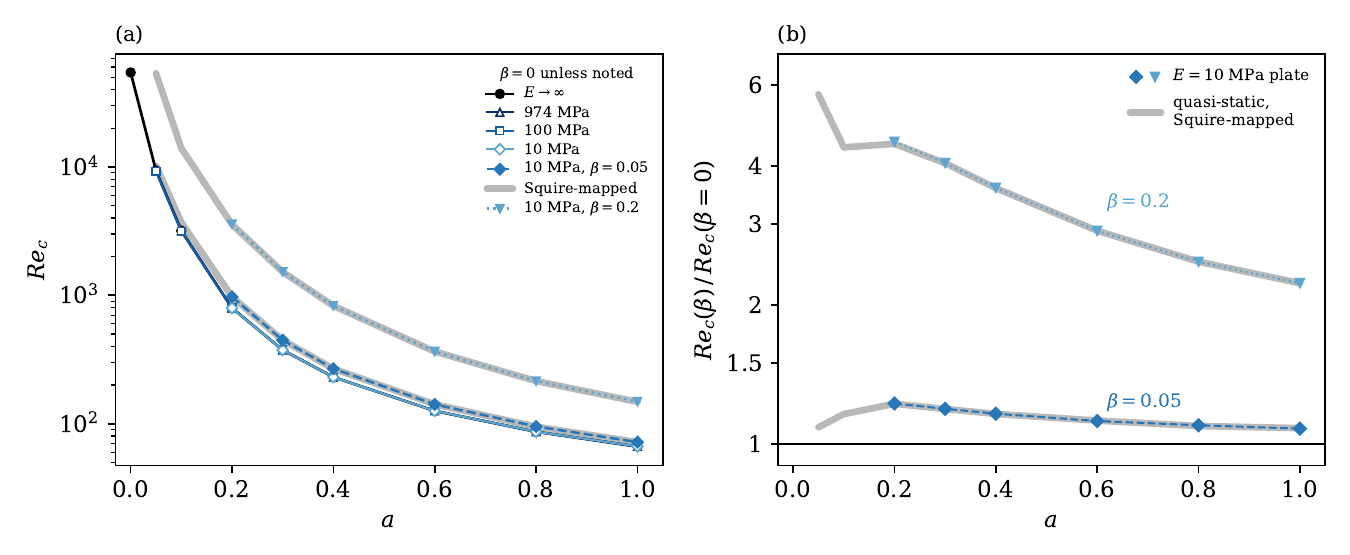}
  \caption{Critical Reynolds number of the Tollmien--Schlichting
  family against permeability: (a) $Re_{c}$; (b)
  $Re_{c}(\beta)/Re_{c}(\beta = 0)$. Black: quasi-static wall
  ($E \to \infty$) at $\beta = 0$. The $10$~MPa lines start at
  $a = 0.2$. Grey: quasi-static wall, Squire-mapped through
  Eqs.~\eqref{eq:squire-map} and~\eqref{eq:sigma2}.}
  \label{fig:poro-Rec-ladder}
\end{figure}

\paragraph{Permeability, not compliance, sets the threshold.}
On the quasi-static admittance wall --- whose $a \to 0$ limit is the
rigid wall, so that its Tollmien--Schlichting family is the rigid-wall
mode continued in permeability --- the neutral point at $a = 0.4$ lies
at $Re_{c} = 231$, $\alpha_{c} = 0.137$, matching the poroelastic
values above to within the bisection resolution,
below one unit in $Re$. Plate compliance therefore leaves the
\emph{onset} unshifted at the precision computed, even though it raises
the growth rate by $16\%$ at the operating point.
At its threshold, then, branch~(A) is the permeability-destabilised TS
mode; that the $a$-continuation at $Re = \num{28000}$ instead reaches
the damped branch~(C) is a reminder that the ordering of the discrete
spectrum is itself Reynolds-number dependent, and the two statements
are made at Reynolds numbers two orders of magnitude apart. Across the
permeability range the threshold falls by nearly three orders
of magnitude, as shown in Fig.~\ref{fig:poro-Rec-ladder}(a), from
$Re_{c} = \num{54380}$ at $a = 0$ through $\num{3182}$ at $a = 0.1$
and $231$ at $a = 0.4$ to $66$ at $a = 1$.  Continuing the family onto
the poroelastic plate, depicted by the plate lines of the same panel,
leaves this sequence unchanged: at $E = 974$, $100$
and $10$~MPa the threshold stays within $0.5\%$ of the admittance
value for every $a \ge 0.2$, comparable to the bisection resolution, and only
at $a \le 0.1$ does the $100$~MPa plate lower it, by $1.5\%$ at
$a = 0.05$ and $0.9\%$ at $a = 0.1$ (the $10$~MPa family could not be
identified unambiguously there, which is why its lines start at
$a = 0.2$).
The oblique thresholds on the $10$~MPa plate lie above the
two-dimensional value at every permeability: at $\beta = 0.05$ by
$22\%$ at $a = 0.2$ and $8\%$ at $a = 1$, and at $\beta = 0.2$ by
factors of $4.5$ and $2.2$ at the same two permeabilities, with the
critical wavenumber moved up to $\alpha_{c} = 0.23$--$0.30$.
Two-dimensional dominance therefore holds over the whole permeability range,
with an obliqueness penalty that shrinks as the wall becomes more
permeable.
These oblique thresholds are those predicted by Squire's map. On the
quasi-static wall the reduction of Sec.~\ref{sec:method-poro-model} is
exact, and the thresholds it gives through
Eqs.~\eqref{eq:squire-map} and~\eqref{eq:sigma2} match the $10$~MPa plate to within $0.5\%$ at
eleven of the twelve sampled pairs $(a, \beta)$ and to $0.8\%$ at the
twelfth, $a = \beta = 0.2$, as shown in
Fig.~\ref{fig:poro-Rec-ladder}(b).
At onset the frequency-dependent plate, for which no Squire
theorem holds, therefore behaves as its quasi-static Squire image. This
is an observation at the sampled walls; it is consistent with plate
compliance leaving the two-dimensional onset unshifted.

\paragraph{Neutral curves.}
Figure~\ref{fig:omega-field}(b) shows the neutral curves of
branch~(A) at six admittances between $0.15$ and $1$, at
$E = 10$~MPa and at a tenfold stiffer plate. Their noses reproduce,
to the resolution of the Reynolds-number grid, the two-dimensional
thresholds above: as the wall becomes more permeable the curves move
to lower Reynolds number, the nose reaching $Re_{c} = 231$ at
$a = 0.4$ and $66$ at $a = 1$, and the unstable region extends to
larger wavenumbers. Over most of the admittance range the two plates
give the same curve, consistent with the unshifted onset found above.

\section{Non-modal transient growth over the porous wall}
\label{sec:res-nonmodal}
\label{sec:disc-context}

Two independent experiments bear on how the linear thresholds computed
above relate to observed behaviour, and both point the same way: rigid-wall
linear stability theory \emph{overpredicts} the stabilising effect of
suction. Fransson and Alfredsson~\cite{fransson2003disturbance} report a
factor of $1.72$ between the measured modal decay rate and linear
theory, and Corelli Grappadelli \emph{et
al.}~\cite{corelli2025grappadelli} find a systematic $e^{N}$
overestimate.
These are facts of context, not claims of the present work; they
reinforce the framing that the modal neutral surface is a
characterisation of the operator rather than a predictor of transition,
which for the ASBL is subcritical and proceeds through the non-modal
mechanism addressed here.
The modal thresholds above lie at $Re = O(10^{3}$--$10^{4})$ for
$a \le 0.1$ and fall below $10^{3}$ only at larger permeability
(Sec.~\ref{sec:res-poro-params}); the ASBL, by contrast, transitions
subcritically, via non-modal (lift-up) growth, at
$Re = O(10^{2}$--$10^{3})$. We therefore compute optimal transient
growth, the mechanism of that transition, directly over the porous
admittance wall. The wall admittance enters the lift-up chain through the
nonzero wall-normal velocity $\hat v(0)$ that it permits; the tangential
no-slip condition $\mathcal{D}\hat v(0) = 0$ is retained, so the
Fransson--Corbett~\cite{fransson2003optimal} energy norm's boundary
term $[\hat v^{*}\,\mathcal{D}\hat v]_0$ vanishes exactly even though
$\hat v(0)\neq 0$, and the by-parts form of the norm needs no
correction.

\begin{figure}[ht!]
  \centering
  \includegraphics[width=\columnwidth]{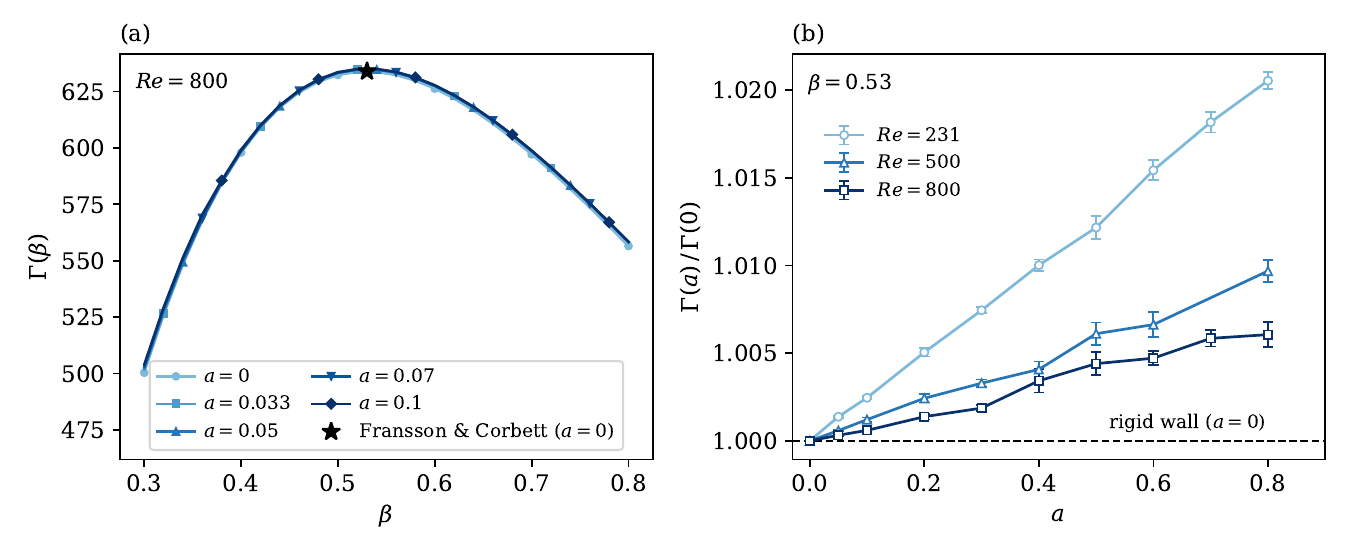}
  \caption{Optimal transient growth over the porous admittance wall.
  (a) $\Gamma(\beta)$ at $Re = 800$ for the five admittances shown.
  (b) The gain $\Gamma$ at $\beta = 0.53$, the location of the optimum to within the error bars, across $a \in [0, 0.8]$ at the three Reynolds numbers shown, each
normalised by its own rigid-wall value (the absolute gains differ by
the $\Gamma \sim Re^{2}$ factor); the omitted point at
  $Re = 500$, $a = 0.7$, is not resolved above the round-off uncertainty
  of the wall row.}
  \label{fig:gbeta-a}
\end{figure}

At $a = 0$ the optimal-growth solver reproduces the rigid-wall
Fransson--Corbett $Re = 800$ optimum
($\Gamma = 633.9$, $t_\Gamma = 917.7$, $\beta = 0.53$) to better than
$0.2\%$.
Increasing permeability changes the optimal transient growth only
weakly: over $a \in [0, 0.1]$ the optimal spanwise wavenumber rises
smoothly from $\beta_{\mathrm{opt}} = 0.529$ to $0.530$ and the optimal
gain rises monotonically from $\Gamma_{\mathrm{opt}} = 633.8$ to
$635.1$ at the resolution of the map ($N = 120$,
$Y_{\max} = 15\,\delta$) --- a change of $0.2\%$ across the
permeability range, as shown in Fig.~\ref{fig:gbeta-a}(a); under grid
refinement the $a = 0.1$ gain
converges to $634.2$, reducing this to $0.06\%$.

The gain follows the standard scaling $\Gamma \propto Re^{2}$,
$t_\Gamma \propto Re$ (ratios $3.998$ and $2.001$ between $Re = 800$
and $Re = 1600$), confirming that the lift-up mechanism, not a modal
instability, governs the growth.

At $a = 0.1$, the most permeable point of Fig.~\ref{fig:gbeta-a}(a),
the least-damped modal eigenvalue is \emph{stable},
$\omega_{i} = -7.2\times10^{-4}$ at $Y_{\max} = 15\,\delta$, and
remains so as the resolution and the domain height are raised.  No
permeability-induced modal instability therefore contaminates the
streamwise-independent branch, and $\Gamma(a = 0.1)$ is well defined.

The weak dependence is not an artefact of the small permeabilities
reachable at $Re = 800$. Figure~\ref{fig:gbeta-a}(b) repeats the
optimisation at $Re = 231$ --- the critical Reynolds number of
branch~(A) at the $a = 0.4$ wall (Sec.~\ref{sec:res-poro-params}), and
hence a Reynolds number at which that wall is marginally unstable to a
two-dimensional wave of that branch --- across $a \in [0, 0.8]$. The optimum stays at
$\beta \approx 0.53$, with $t_\Gamma$ within $1\%$ of $264$ for
$a \le 0.7$; at that fixed $\beta = 0.53$ the gain
rises monotonically from $\Gamma = 53.21$ at $a = 0$ to
$54.31$ at $a = 0.8$: a change of $2.1\%$ over an eightfold wider
permeability range than panel~(a) spans.
The $\beta$-optimised gain follows the same rise but, its location
being poorly determined at large $a$, not monotonically; the
fixed-$\beta$ series is the one plotted. Repeating the sweep at the
same $\beta$ at $Re = 500$ and $Re = 800$ gives $247.79 \to 250.19$ and
$633.83 \to 637.67$ over the same range, changes of $1.0\%$ and
$0.6\%$: the change times the Reynolds number is constant to $2\%$, so
permeability enters the gain through the group $a/Re$, and its
effect weakens as the Reynolds number rises. Panel~(b) therefore
normalises each series by its own rigid-wall gain, the absolute values
spanning a factor $(800/231)^{2}$. All three reproduce the
Fransson--Corbett scaling laws at their own Reynolds number, to $0.8\%$
in $\Gamma$ and $0.4\%$ in $t_\Gamma$ ($0.99\times10^{-3}Re^{2}$ and
$1.147\,Re$). The
streamwise-independent branch is stable at every $a$ sampled, so
$\Gamma_{\mathrm{opt}}$ is well defined throughout: the modal
instability that sets $Re_{c}$ lives at $\alpha \approx 0.14$,
$\beta = 0$, a different Fourier mode from the $\alpha = 0$ optimum.
The converse also holds: at the optimum's own spanwise wavenumber,
$\beta = 0.53$, the Tollmien--Schlichting family continued onto the
$10$~MPa plate is damped at every permeability of
Fig.~\ref{fig:poro-Rec-ladder} over $3\times10^{3} \le Re \le 3\times10^{4}$ and
$0.10 \le \alpha \le 0.75$, its least-damped point being
$c_i = -2.5\times10^{-3}$ at $a = 1$, $Re = 5000$, $\alpha = 0.30$;
the lift-up optimum lies at an obliqueness the modal instability never
reaches.

The error bars in Fig.~\ref{fig:gbeta-a}(b) reflect a resolution limit
particular to this wall: the round-off error of the admittance row,
which contains $\mathcal{D}^{3}$, grows with $N$ while the
discretisation error falls, so the attainable accuracy is best near
$N = 200$. Each bar is the scatter of $\Gamma(\beta = 0.53)$ under a
random round-off-level perturbation of that row. The rise across the range exceeds the largest bar
by a factor of about $9$ at $Re = 800$ and $30$ at $Re = 231$, so the
trend is resolved; the
ordering of individual neighbouring points is not.
Over both permeability ranges, then, wall permeability is not by itself
a lever on the lift-up mechanism.

\section*{Conclusion}\label{sec:conclusion}

The three-dimensional modal stability of the asymptotic suction
boundary layer has been computed from the modified Orr--Sommerfeld
equation, with the spanwise wavenumber $\beta$ as the primary
parameter, together with its non-modal counterpart, optimal transient
growth over the permeable wall in the Fransson--Corbett energy norm.  Over the rigid wall the
$\beta = 0$ critical point
$(Re_{c}, \alpha_{c}, c_{r}) = (\num{54378.7},\,0.1555,\,0.14985)$
matches the hypergeometric result of Yalcin et al.\
\cite{yalcin2021temporal} to within $0.0001\%$, and the neutral apex
$Re_{c}^{3D}(\beta)$ rises monotonically by a factor of $2.32$ over
$\beta \in [0,\,0.152]$ while the apex wavenumber slides from $0.1555$
to $0.0848$.  That surface is the exact re-minimized image of the
two-dimensional neutral curve under the Squire transformation
(Eq.~\eqref{eq:squire-map}), and stands as verified reference
data for the rigid wall; the closed-form estimate that
appears to show a departure misapplies the theorem by holding the apex
fixed, and overestimates $Re_{c}^{3D}$ by a factor of up to $2.05$
(Sec.~\ref{sec:res-beta-sweep}).  Normalised by the wave-aligned
velocity $\hat q = (\alpha\hat u + \beta\hat w)/k$, the eigenfunctions
show $|\hat v|$ essentially unchanged by three-dimensionality, its
apparent suppression being an artifact of normalising by $\hat u$
alone rather than by the wave-aligned $\hat q$
(Appendix~\ref{app:verification}).

Beyond the rigid wall the two-dimensional restriction can no longer be
justified.  For the poroelastic (compliant, permeable) wall of
Pluvinage, Kourta and Bottaro \cite{pluvinage2015poroelastic} the wall admittance is frequency
dependent, so an oblique mode maps onto a two-dimensional problem over
a \emph{different}, effectively stiffer wall, and oblique dominance
becomes a genuine possibility; that is the mechanism by which
three-dimensional modes can be most unstable over compliant walls
(Yeo~\cite{yeo1992three}; Carpenter and
Gajjar~\cite{carpenter1990general}).  The analysis reported here is, to
the best of our knowledge, the first 3D stability analysis of the
poroelastic ASBL.
Pluvinage \emph{et al.}~\cite{pluvinage2015poroelastic} restricted the
same wall to two dimensions by invoking Squire's theorem, their
earlier study of swept and unswept pressure-gradient boundary
layers~\cite{pluvinage2014stability} computed oblique modes only in the
swept configuration, where the base flow has a crossflow component, and
Tilton and
Cortelezzi~\cite{tilton2015stability} settled the question for the
quasi-static (frequency-independent) porous wall, where the reduction
is exact.  The direct scans reported here are therefore, to the best
of our knowledge, the \emph{first test of the 2D-sufficiency
assumption for a poroelastic wall in a 2D base flow}.  They find
two-dimensional disturbances to remain the most dangerous at the walls
examined, on both branches: obliqueness stabilises the
Tollmien--Schlichting mode rapidly and monotonically for the near-rigid
Fransson--Alfredsson plate and for soft plates ($E = 10$--$30$~MPa)
alike, and the $\alpha$-re-optimised growth rate of the unstable
porous-core branch decreases monotonically with $\beta$.  This
dominance is observed, not proved: the frequency-dependent wall admits
no Squire theorem, and the scans sample specific walls and Reynolds
numbers.

That unstable branch is carried by the quasi-static porous core and
enhanced by plate flexibility.  It is a single smooth eigenvalue family
across the full permeability range, whose zero-permeability limit is a
compliance-driven instability of the elastic, impermeable wall, so
either permeability or compliance alone sustains it; its threshold,
however, is set by permeability alone, the same neutral point being
recovered on the quasi-static admittance wall.  That threshold,
$Re_{c} = 231$ at $a = 0.4$, lies a factor of $236$ below the
rigid-wall value and of the same order as, though below, the Reynolds
numbers at which the ASBL is observed to transition, and it stays of order $10^{2}$ across
$0.4 \le a \le 1$, as shown in Fig.~\ref{fig:poro-Rec-ladder}.  It is
the threshold of this branch on the scanned wavenumber range; a
separate long-wave compliance mode, unstable below that range at this
wall, is left to future work.  (The branch's transition to
\emph{absolute} instability through mode coalescence is the
established result of Pluvinage et al.\
\cite{pluvinage2015poroelastic} and was not recomputed here.)

The ASBL transitions subcritically, through non-modal (lift-up) growth
at Reynolds numbers of order $10^{2}$--$10^{3}$.  That is two orders of magnitude
below the rigid-wall modal threshold, though of the same order as the
branch-(A) threshold of the soft, highly permeable wall.  These modal
surfaces, rigid or poroelastic, therefore characterise the linearised
operator; they are not predictors of transition.  The optimal transient-growth computation over the permeable wall
addresses that regime directly; again to the best of our knowledge, \emph{no
porous-wall boundary-layer non-modal study exists}.  Its message is a
negative result, and a useful one: the
lift-up gain at the optimal spanwise wavenumber changes by only $0.06\%$ over $a \in [0, 0.1]$
at $Re = 800$ and $2.1\%$ over $a \in [0, 0.8]$ at $Re = 231$, and its
spanwise wavenumber stays near $0.53$, even though the
same permeability range carries the modal critical Reynolds number
from $\num{54380}$ at $a = 0$ through $231$ at $a = 0.4$.  Isotropic
wall permeability is not, by itself, a lever on the dominant
subcritical growth mechanism.

The results provide quantitative reference data for wind-tunnel
transition experiments over rigid, porous and poroelastic suction
panels.  Three extensions follow directly: tracing the long-wave
compliance mode below the wavenumber range scanned here, a
Briggs--Bers computation to locate the absolute-instability threshold
of the porous-core branch, and a spatially developing suction ramp
$V_{w}(x)$ to place the modal thresholds in a non-parallel setting.
\appendix

\section{Rigid-wall reference results and solver verification}
\label{app:verification}

This appendix collects two kinds of supporting material. The first is
the rigid-wall reference data of Sec.~\ref{sec:results}: because that
wall lies within reach of Squire's transformation, its
three-dimensional neutral surface and disturbance structure are
exactly derivable from the two-dimensional problem, so they are
reported here as a reference surface and as reference data for
experiments, not as results in their own right. The second is the
solver verification itself: the discrete-mode drift diagnostic, the
spatial--temporal dispersion-surface pairing and the benchmark
eigenvalues.

\subsection{Three-dimensional neutral surface}
\label{app:neutral-surface}

\begin{figure}[ht!]
  \centering
  \begin{minipage}[t]{0.49\textwidth}
    \raggedright (a)\par
    \centering
    \includegraphics[width=\textwidth]{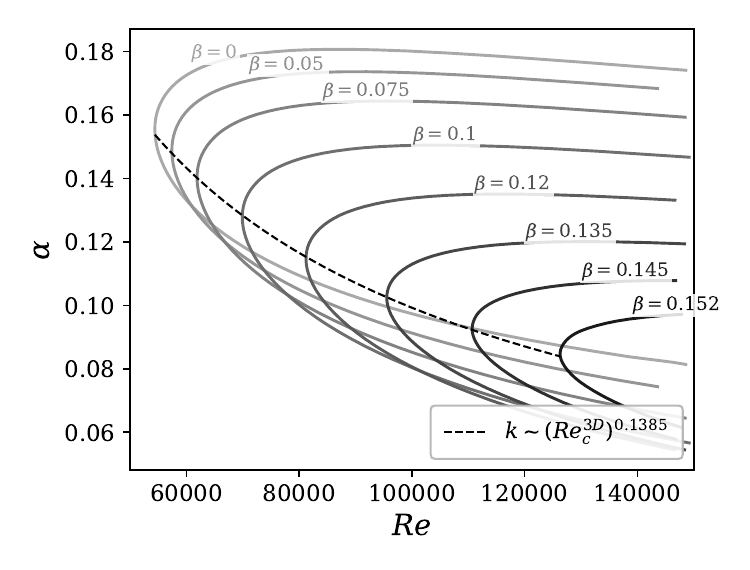}
  \end{minipage}
  \hfill
  \begin{minipage}[t]{0.49\textwidth}
    \raggedright (b)\par
    \centering
    \includegraphics[width=\textwidth]{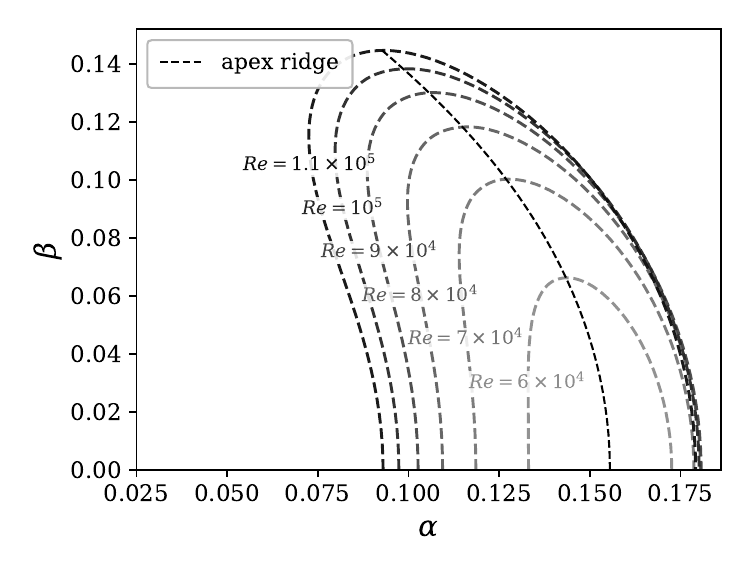}
  \end{minipage}
  \caption{Two projections of the three-dimensional neutral surface
  of the modified-OS ASBL.  (a)~Neutral curves in the $(Re, \alpha)$
  plane for eight representative values $\beta \in [0,\,0.152]$,
  plotted to $Re = 1.5\times10^{5}$, just above the $\beta = 0.152$
  apex (the high-$Re$ continuation of the curves carries no
  transition-relevant information); the dashed black line traces the
  apexes, along which $k \sim (Re_{c}^{3D})^{0.1385}$.  (b)~$Re_{\text{neut}}(\alpha, \beta)$ contours at $Re = 6\times 10^{4}$
  to $1.1\times 10^{5}$ in the $(\alpha, \beta)$ plane; the dashed
  black line is the apex ridge $(\alpha_{c}^{3D}(\beta), \beta)$.}
  \label{fig:neutral-combined}
\end{figure}

Figure~\ref{fig:neutral-combined}(a) shows the
neutral-curve family ($\omega_{i} = 0$) for various $\beta$ from $0$
to $0.152$ in the $(Re, \alpha)$ plane.  The apex of each curve is
its critical condition, which, after the apex refinement of
Sec.~\ref{sec:method-numerical}, shifts from
$(Re, \alpha) = (\num{54378.7},\,0.1555)$ at $\beta = 0$ to
$(Re, \alpha) = (\num{126285.8},\,0.0848)$ at $\beta = 0.152$
(Table~\ref{tab:beta-sweep}).  The
dashed black line traces these apexes; along it the wavenumber
$k = (\alpha^{2} + \beta^{2})^{1/2}$ follows
$k \sim (Re_{c}^{3D})^{0.1385}$.

The accompanying contour map of $Re_{\text{neut}}$ in the
$(\alpha,\beta)$ plane, as depicted in Fig.~\ref{fig:neutral-combined}(b),
completes the three-dimensional stability map.  Each contour
bounds the unstable wavenumber domain at the corresponding
Reynolds number, and the apex ridge bends from
$(\alpha, \beta) = (0.1555,\,0)$ toward lower streamwise wavenumber
as $\beta$ increases, in line with the monotonic decrease of
$\alpha_{c}^{3D}$ in Table~\ref{tab:beta-sweep}.

\subsection{Three-dimensional disturbance structure}
\label{sec:res-disturbance}

\begin{figure}[ht!]
  \centering
  \begin{minipage}{0.8\textwidth}
    \raggedright (a)\par
    \centering
    \includegraphics[width=\textwidth]{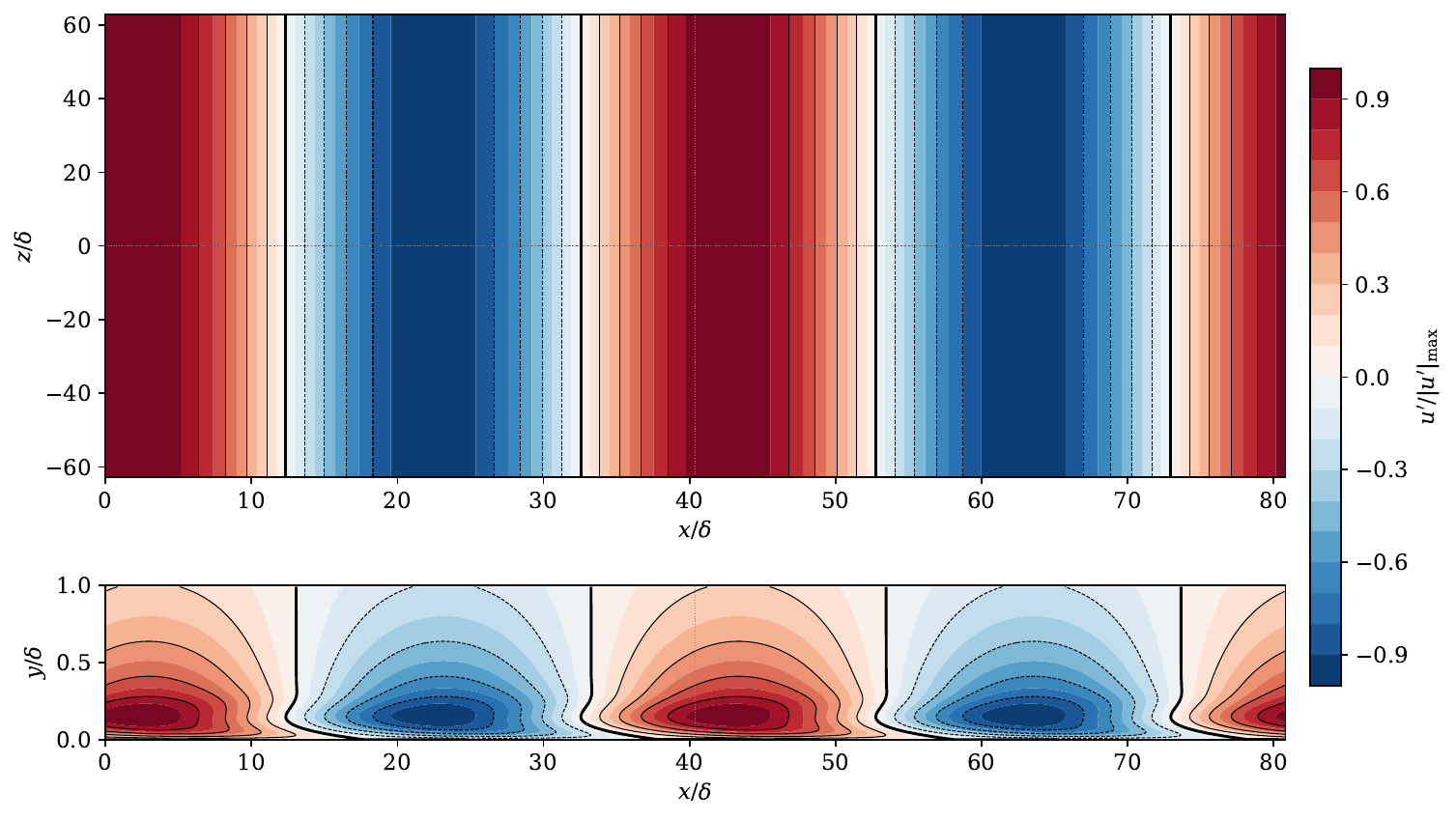}
  \end{minipage}\\[6pt]
  \begin{minipage}{0.8\textwidth}
    \raggedright (b)\par
    \centering
    \includegraphics[width=\textwidth]{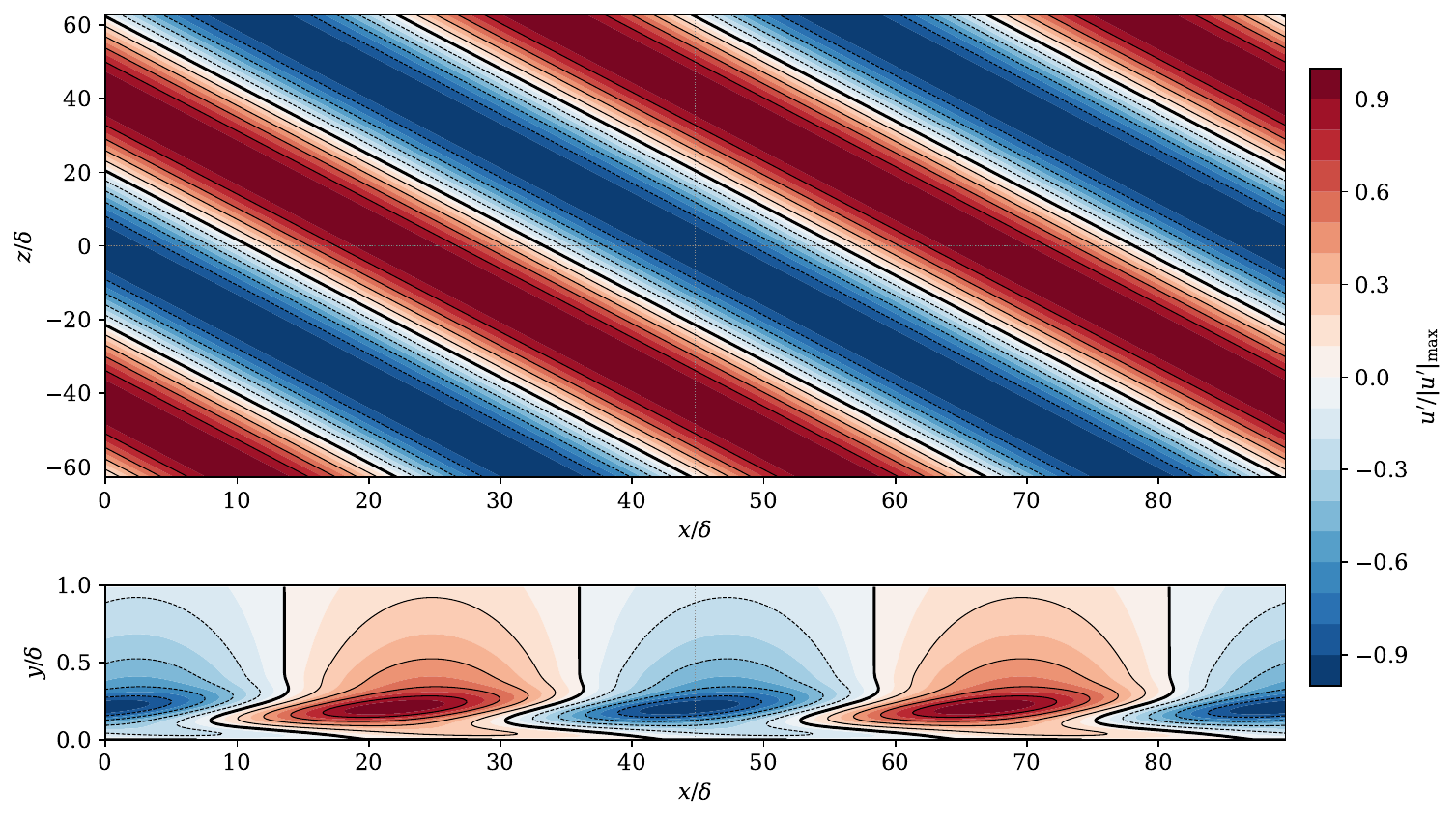}
  \end{minipage}
  \caption{Streamwise velocity fluctuation $u'$ (normalised by
  $\max|u'|$) of (a)~the two-dimensional TS mode at the critical
  point, $(Re, \alpha) = (\num{54378.7},\,0.1555)$, $\beta = 0$, and
  (b)~the oblique TS mode at the three-dimensional apex for
  $\beta = 0.075$, $(Re, \alpha) = (\num{61862.2},\,0.1402)$.  In
  each pair the top panel is the wall-parallel $(x, z)$ plane and the
  bottom panel the side view $(x, y)$ at $z = 0$.  The
  two-dimensional mode is spanwise-uniform (straight,
  spanwise-parallel rolls), whereas the oblique mode forms stripes
  tilted $\approx 28^{\circ}$ from the spanwise direction; both are
  wall-localised, the two-dimensional mode peaking near
  $y \approx 0.15\,\delta$ and the oblique near
  $y \approx 0.21\,\delta$.}
  \label{fig:asbl-curl-v}
\end{figure}

The physical structure of an oblique disturbance, the kind whose
critical threshold the $\beta$-sweep quantifies, is illustrated by
contrasting the disturbance fields of the two-dimensional and oblique
TS modes.
Figure~\ref{fig:asbl-curl-v} contrasts the streamwise velocity
fluctuation $u'$ of the two-dimensional TS mode at the critical
point, $(Re, \alpha, \beta) = (\num{54378.7},\,0.1555,\,0)$, with
that of the oblique TS mode at its three-dimensional apex for
$\beta = 0.075$ (Table~\ref{tab:beta-sweep}),
$(Re, \alpha, \beta) = (\num{61862.2},\,0.1402,\,0.075)$.  At $\beta = 0$
the mode appears as spanwise-parallel TS-wave rolls with streamwise
wavelength $\lambda_{x} = 2\pi/\alpha \approx 40.4\,\delta$, whereas the
oblique mode forms long stripes whose wave vector $(\alpha, \beta)$
is tilted from the \emph{streamwise} direction by
$\arctan(\beta/\alpha) \approx 28.1^{\circ}$ (equivalently
$61.9^{\circ}$ from the spanwise direction); as the constant-phase
stripes are perpendicular to the wave vector, they are tilted
$\approx 28.1^{\circ}$ from the spanwise direction (the convention
fixed by the $\beta \to 0$ limit, where the disturbance must reduce
to spanwise-parallel rolls).  The streamwise
wavelength of the oblique TS mode is
$\lambda_{x} = 2\pi/\alpha \approx 44.8\,\delta$ and its spanwise
wavelength $\lambda_{z} = 2\pi/\beta \approx 83.8\,\delta$.  In both
cases the side view at $z = 0$ confirms that the disturbance is
wall-localised, the two-dimensional mode peaking near
$y \approx 0.15\,\delta$ and the oblique mode near
$y \approx 0.21\,\delta$.

\begin{figure}[ht!]
  \centering
  \includegraphics[width=\textwidth]{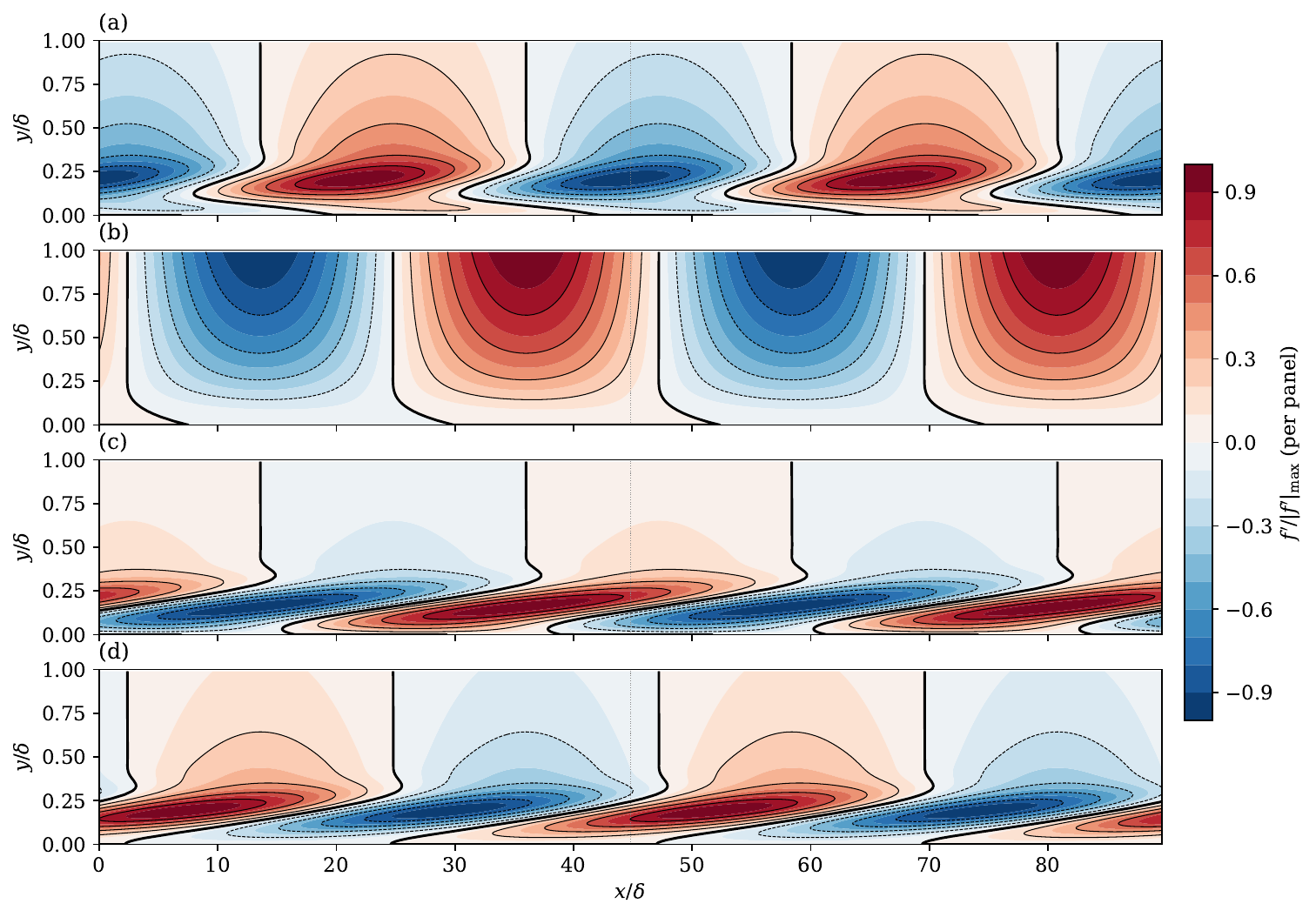}
  \caption{Side views $(x, y)$ at $z = 0$ of the four disturbance
  fields of the oblique TS mode at the three-dimensional apex
  for $\beta = 0.075$, $(Re, \alpha) = (\num{61862.2},\,0.1402)$:
  (a)~streamwise velocity $u'$, (b)~wall-normal velocity $v'$,
  (c)~spanwise velocity $w'$ and (d)~wall-normal vorticity $\eta'$,
  each normalised by its own per-panel maximum.  The wall-attached
  components $u'$, $w'$ and $\eta'$ peak at $y/\delta \approx 0.21$,
  $0.16$ and $0.19$, respectively, whereas $v'$ grows away from
  the wall, with its maximum beyond the plotted window at
  $y/\delta \approx 1.9$.}
  \label{fig:asbl-squire-eta}
\end{figure}

Figure~\ref{fig:asbl-squire-eta} shows the four disturbance fields
of the oblique mode in the $(x, y)$ plane at $z = 0$: the
streamwise velocity $u'$, the wall-normal velocity $v'$, the
spanwise velocity $w'$ and the wall-normal vorticity $\eta'$ in
panels~(a)--(d), respectively, reconstructed from the modified
Orr--Sommerfeld and Squire eigenfunctions at the three-dimensional
apex for this $\beta$,
$(Re, \alpha, \beta) = (\num{61862.2},\,0.1402,\,0.075)$.  Each field is normalised by its
own per-panel maximum.  Three of the four components, $u'$, $w'$
and $\eta'$, are wall-attached, reaching their maximum at
$y/\delta \approx 0.2108$, $0.1582$ and $0.1922$, respectively,
while the wall-normal velocity $v'$ is the only component with
appreciable amplitude away from the wall, its maximum lying beyond
the plotted window at $y/\delta \approx 1.9142$.

\begin{figure}[ht!]
  \centering
  \includegraphics[width=\textwidth]{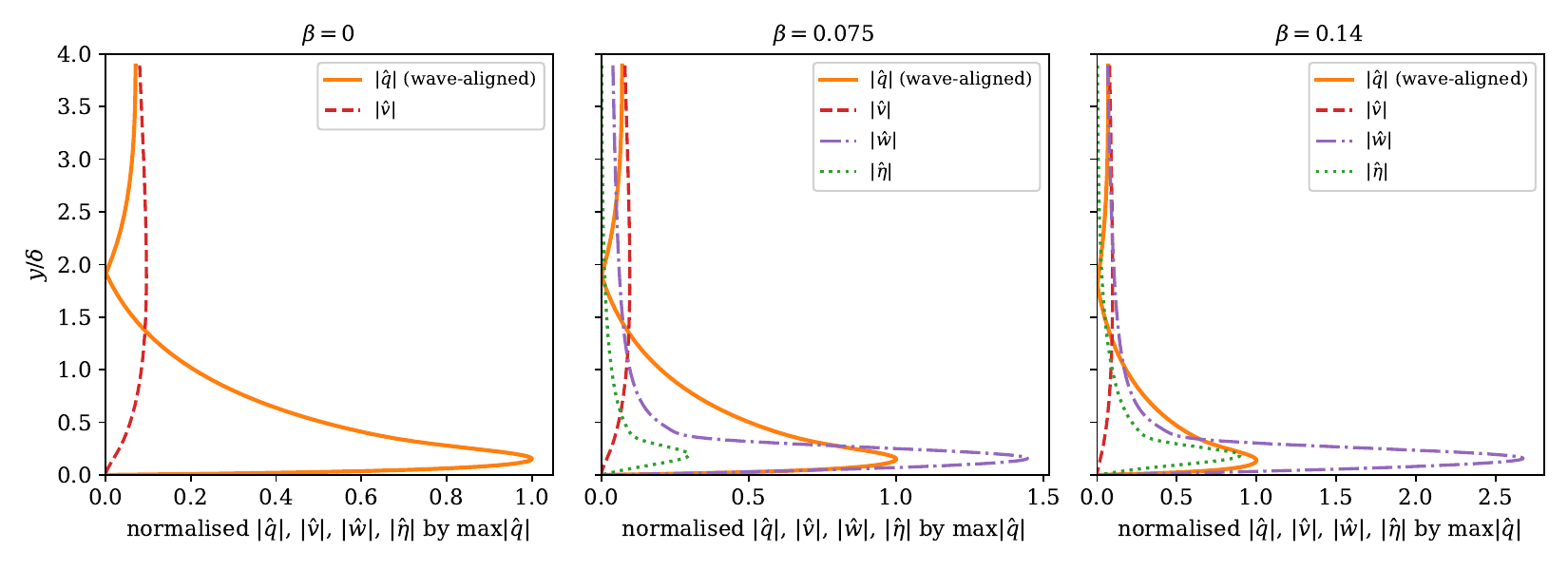}
  \caption{Moduli of the TS eigenfunction components $|\hat v|$,
  $|\hat w|$ and $|\hat\eta|$ at the three-dimensional apex
  $(Re_{c}^{3D}(\beta), \alpha_{c}^{3D}(\beta))$ for $\beta = 0$
  (left), $0.075$ (centre) and $0.14$ (right), normalised by the
  \emph{wave-aligned} velocity $\max|\hat q|$,
  $\hat q = (\alpha\hat u + \beta\hat w)/k$, the Squire-invariant
  partner of $\hat v$ under the map, shown alongside as the solid
  reference curve; the streamwise component
  $\hat u$ alone is not Squire-invariant once $\beta \neq 0$ and is
  therefore not used as the normalising reference here; the raw $u'$
  field is shown instead in Fig.~\ref{fig:asbl-curl-v}.  The horizontal
  scale differs between panels, so that the
  $|\hat w|$ peaks, $1.45$ and $2.67$ times $\max|\hat q|$ at
  $\beta = 0.075$ and $0.14$, are shown in full.}
  \label{fig:eigfun-beta}
\end{figure}

Figure~\ref{fig:eigfun-beta} shows the TS-mode disturbances at
the critical point ($Re = \num{54378.7}$, $\alpha = 0.1555$, $\beta = 0$)
and at the three-dimensional apexes of Table~\ref{tab:beta-sweep} for
$\beta = 0.075$ ($Re = \num{61862.2}$, $\alpha = 0.1402$) and
$\beta = 0.14$ ($Re = \num{102314.8}$, $\alpha = 0.0978$), normalised by
$\max|\hat q|$ as described in its caption.  The wall-normal velocity amplitude is essentially
unchanged by obliqueness under this normalisation:
$\max|\hat v|/\max|\hat q| = 0.0957$, $0.0964$ and $0.0981$ at
$\beta = 0$, $0.075$ and $0.14$ respectively, agreeing to within
$3\%$ across the full sweep, and its peak lies at
$y/\delta \approx 1.8$--$1.9$ in every case.  Normalising instead
by $\max|\hat u|$ makes $\max|\hat v|/\max|\hat u|$ fall from
$0.0957$ to $0.0209$ over the same range. That apparent suppression is
an artifact of comparing $\hat v$ against the streamwise
component $\hat u$ rather than against its Squire-invariant
partner $\hat q$: $\max|\hat q|/\max|\hat u|$ itself falls from $1.00$
to $0.21$ as $\hat u$ and $\hat w$ increasingly mix into $\hat q$ and
its orthogonal complement with growing $\beta$.  Finally, the spanwise
velocity $|\hat w|$ and the wall-normal vorticity $|\hat\eta|$, both
zero at $\beta = 0$, grow with obliqueness across the three cases
shown.

\subsection{Solver verification: discrete-mode classification,
dispersion-surface pairing and benchmark eigenvalues}
\label{app:solver-verification}

The discrete-mode classification behind the temporal results of
Sec.~\ref{sec:res-critical} is tabulated first.
Table~\ref{tab:asbl-modes} reports the three-resolution drift diagnostic
for six representative eigenvalues at the reference point: each
candidate is recomputed at the two overlapping brackets
$N \in \{120, 160, 200\}$ and $N \in \{160, 200, 250\}$, and the
drifts $\Delta_{1}$ and $\Delta_{2}$ across the primary and
secondary brackets separate the discrete modes (the dominant
Tollmien--Schlichting mode, mode~1, and the eigenvalues at indices
17, 24 and 29) from the near-free-stream pseudo-modes of the
continuous-spectrum cluster (indices 2, 3) by more than four orders
of magnitude.

\begin{table}[!htbp]
  \caption{Selected modified-OS temporal eigenvalues at the reference
  point $(Re,\alpha) = (\num{54379.5},\,0.155)$, $\beta = 0$.
  $\Delta_{1}$ and $\Delta_{2}$ are the eigenvalue drifts across the
  primary and secondary resolution brackets; the TS row is
  highlighted.}
  \label{tab:asbl-modes}
  \begin{ruledtabular}
  \footnotesize
  \begin{tabular}{rrrrrrrl}
    Idx & $c_{r}$ & $c_{i}$ & $\omega_{r}$ & $\omega_{i}$
       & $\Delta_{1}$ & $\Delta_{2}$ & verdict \\
    \colrule
    \cellcolor{Gray}\textbf{1}
       & \cellcolor{Gray}$\mathbf{0.14982}$
       & \cellcolor{Gray}$\mathbf{-1.92\!\times\!10^{-7}}$
       & \cellcolor{Gray}$\mathbf{+0.0232}$
       & \cellcolor{Gray}$\mathbf{-2.98\!\times\!10^{-8}}$
       & \cellcolor{Gray}$\mathbf{4.4\!\times\!10^{-8}}$
       & \cellcolor{Gray}$\mathbf{6.9\!\times\!10^{-7}}$
       & \cellcolor{Gray}\textbf{discrete (TS)} \\
    2  & $0.9480$ & $-4.29\!\times\!10^{-2}$
       & $+0.1469$ & $-6.64\!\times\!10^{-3}$
       & $1.24\!\times\!10^{-2}$ & $1.18\!\times\!10^{-2}$
       & pseudo (cont.\ sp.) \\
    3  & $0.9434$ & $-4.54\!\times\!10^{-2}$
       & $+0.1462$ & $-7.03\!\times\!10^{-3}$
       & $1.42\!\times\!10^{-2}$ & $1.26\!\times\!10^{-2}$
       & pseudo (cont.\ sp.) \\
    17 & $0.2368$ & $-8.61\!\times\!10^{-2}$
       & $+0.0367$ & $-1.34\!\times\!10^{-2}$
       & $2.3\!\times\!10^{-8}$ & $3.3\!\times\!10^{-7}$
       & discrete \\
    24 & $0.1201$ & $-1.18\!\times\!10^{-1}$
       & $+0.0186$ & $-1.83\!\times\!10^{-2}$
       & $2.2\!\times\!10^{-8}$ & $4.8\!\times\!10^{-7}$
       & discrete \\
    29 & $0.3221$ & $-1.38\!\times\!10^{-1}$
       & $+0.0499$ & $-2.14\!\times\!10^{-2}$
       & $6.3\!\times\!10^{-8}$ & $3.0\!\times\!10^{-7}$
       & discrete \\
  \end{tabular}
  \end{ruledtabular}
\end{table}

\begin{figure}[ht!]
  \centering
  \includegraphics[scale=0.55]{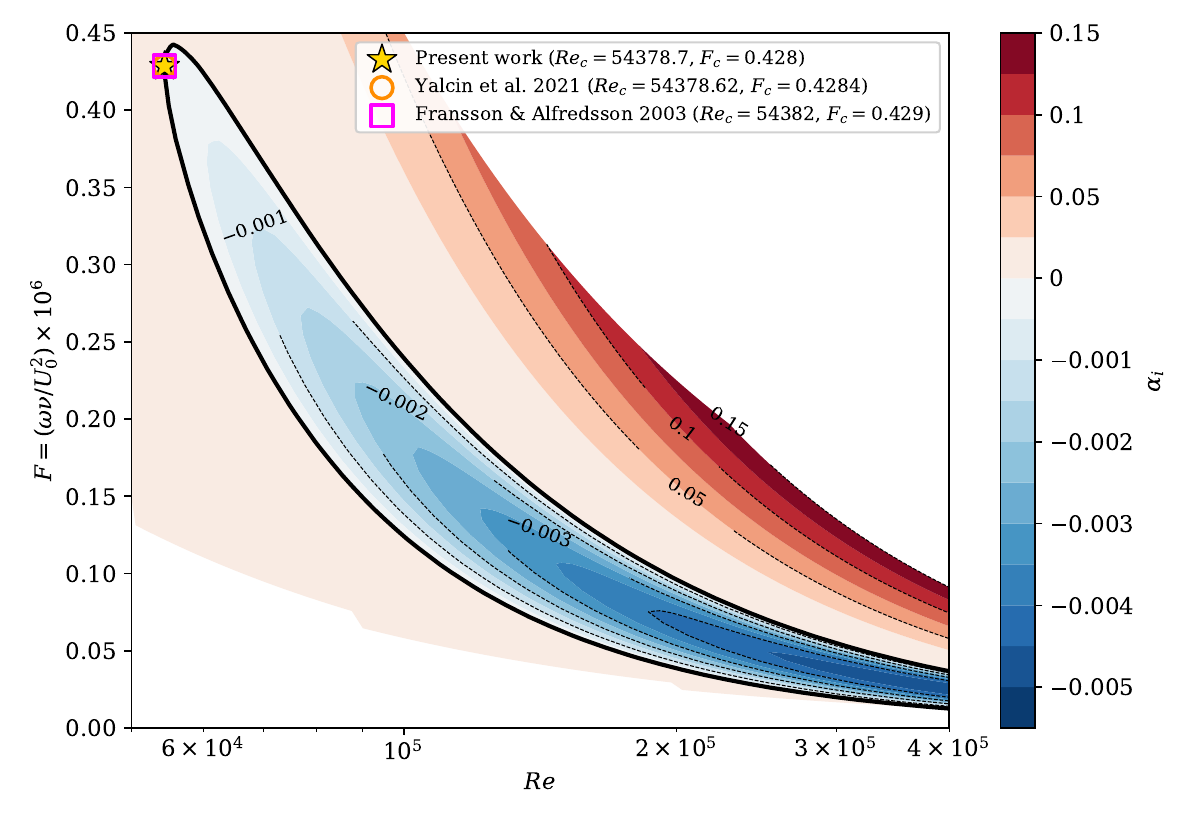}
  \caption{Spatial growth rate $\alpha_{i}(Re, F)$ of the asymptotic
  suction boundary layer obtained from the modified Orr--Sommerfeld equation, with $F = (\omega\nu/U_{0}^{2})\times 10^{6}$ the reduced frequency.
  The strongest amplification, $\alpha_{i} \approx -5.30\times 10^{-3}$ at
  $Re \approx 8.1\times 10^{5}$ and $F \approx 0.009$, lies beyond the
  plotted window.  The present critical point
  (Table~\ref{tab:rec-compare}; star) is marked
  together with the values of Yalcin et al.\
  \cite{yalcin2021temporal} (circle) and Fransson and Alfredsson
  \cite{fransson2003disturbance} (square).}
  \label{fig:alpha-field}
\end{figure}

The spatial growth rate $\alpha_{i}$ over the full $(Re, F)$ plane is
shown in Fig.~\ref{fig:alpha-field}, where
$F = (\omega\nu/U_{0}^{2})\times 10^{6}$ is the conventional
reduced frequency and negative $\alpha_{i}$ denotes spatially
amplifying disturbances.  The neutral curve $\alpha_{i} = 0$ is
overlaid as the heavy black line; the critical point of
Table~\ref{tab:rec-compare}, at $F_{c} = 0.428$, is marked and agrees
with the values of Yalcin et al.\ \cite{yalcin2021temporal} and
Fransson and Alfredsson \cite{fransson2003disturbance}.

At the reference point, which in spatial form is
$(Re, F) = (\num{54379.5},\,0.4270)$, the same three-resolution
drift diagnostic (Table~\ref{tab:asbl-modes}) is applied to the
spatial eigenvalue spectrum.  The spatial eigenvalue
problem, quartic in $\alpha$, is linearised in companion form
\cite{bridges1984differential}, and its discrete branches are isolated
by shift-invert iteration.  The three damped discrete modes of
Table~\ref{tab:asbl-modes} also pair, to within $0.004$--$0.14\%$ in
phase speed, but their spatial drifts, $1\times10^{-4}$--$9\times10^{-4}$,
lie four to five orders of magnitude above the TS drift below, so only
the TS pairing is resolved.  The dispersion-surface
pairing of the dominant TS mode is summarised in
Table~\ref{tab:asbl-modes-tvs}: pairing the temporal TS mode with the
spatial eigenvalue obtained at the TS frequency recovers
$\alpha_{r}^{\text{spat}} = 0.15500$ with drift
$1.8\times 10^{-8}$ and a phase-speed match
$|c_{r}^{\text{spat}} - c_{r}^{\text{temp}}| / c_{r}^{\text{temp}} =
0.003\%$. This is a direct check that the temporal and spatial
formulations are two cuts of the same dispersion surface; they
coincide exactly at any neutral point.

\begin{table}[!htbp]
  \caption{Dispersion-surface pairing of the dominant TS mode at the
  reference point $(Re, F) = (\num{54379.5},\,0.4270)$.  The spatial
  OSE is solved at the TS frequency
  $\omega = \alpha\,c_{r}^{\text{temp}}$; $\Delta_{N}$ is the
  worst-case three-resolution drift and ``match'' reports
  $|c_{r}^{\text{spat}} - c_{r}^{\text{temp}}| / c_{r}^{\text{temp}}$
  in per cent.  The three damped modes of Table~\ref{tab:asbl-modes}
  are omitted; their pairings are available from the corresponding
  author with the other data.}
  \label{tab:asbl-modes-tvs}
  \begin{ruledtabular}
  \footnotesize
  \begin{tabular}{rrrrrrrl}
    Idx & $c_{r}^{\text{temp}}$ & $\omega$
         & $\alpha_{r}^{\text{spat}}$ & $c_{r}^{\text{spat}}$
         & match & $\Delta_{N}$ & verdict \\
    \colrule
    \cellcolor{Gray}\textbf{1}
       & \cellcolor{Gray}$\mathbf{0.14982}$
       & \cellcolor{Gray}$\mathbf{0.0232}$
       & \cellcolor{Gray}$\mathbf{0.15500}$
       & \cellcolor{Gray}$\mathbf{0.14982}$
       & \cellcolor{Gray}$\mathbf{0.003}$\textbf{\,\%}
       & \cellcolor{Gray}$\mathbf{1.8\!\times\!10^{-8}}$
       & \cellcolor{Gray}\textbf{discrete (TS)} \\
  \end{tabular}
  \end{ruledtabular}
\end{table}

The solver's eigenvalue validation rests on the plane-Poiseuille
eigenvalue of Orszag~\cite{orszag1971accurate}, reproduced by the
solver's regression tests, and, for the ASBL itself, on the critical
point of Table~\ref{tab:rec-compare} and the spatial--temporal pairing
of Table~\ref{tab:asbl-modes-tvs}.

\section*{Acknowledgments}

The second author acknowledges support from the Fulbright Visiting Scholar Program.

\section*{Conflict of interest}

The authors have no conflicts to disclose.

\section*{Data availability statement}

The data that support the findings of this study are available from
the corresponding author upon reasonable request.

\bibliography{ressa_pof}

\end{document}